\pdfoutput=1   
\documentclass[acmsmall, nonacm]{acmart}

\usepackage{docmute}
 
\AtBeginDocument{%
  }

\usepackage{placeins}
\usepackage{pgf}
 
\pgfkeys{/pgf/number format/.cd, fixed, fixed zerofill, precision=3, 1000 sep={}}
\newcommand{\rnd}[1]{\pgfmathprintnumber{#1}}
 
\usepackage{mdframed}
\usepackage{tabularx}
\usepackage{array}
\usepackage{multirow}
\usepackage{enumitem}
 
\definecolor{accentpurple}{RGB}{78, 42, 132}
\definecolor{execlightgray}{RGB}{245, 245, 245}
\definecolor{execdarkgray}{RGB}{80, 80, 80}
\definecolor{rulecolor}{RGB}{0, 84, 166}

\newlist{execitemize}{itemize}{2}
\setlist[execitemize]{leftmargin=1.2em, itemsep=2pt, parsep=0pt, topsep=4pt,
  label=\textcolor{accentpurple}{\textbullet}}
 
\newmdenv[
  backgroundcolor=execlightgray, linecolor=accentpurple, linewidth=3pt,
  topline=false, bottomline=false, rightline=false,
  innerleftmargin=12pt, innerrightmargin=12pt,
  innertopmargin=8pt, innerbottommargin=8pt,
  skipabove=6pt, skipbelow=6pt
]{calloutbox}
 
\begin{document}
 
\begin{titlepage}
  \thispagestyle{empty}

\settopmatter{printfolios=false, printacmref=false}
\renewcommand\footnotetextcopyrightpermission[1]{}

\thispagestyle{empty}
\null
\vfill

\begin{flushleft}

{\libertineSB\LARGE D//F Grant Report:\\
The Sociotechnical Repercussions of FOSS Engineering Processes and Code Classification\par}

\vspace{1cm}

{\large
MATTHEW GAUGHAN, Northwestern University \\[0.1cm]
AARON SHAW, Northwestern University\\[0.1cm]
DARREN GERGLE, Northwestern University\\[0.6cm]
\today
\par}

\end{flushleft}

\vfill
\null
\newpage

\end{titlepage}
 
\newgeometry{margin=1in, top=0.75in, bottom=0.75in}
\begingroup
  \setlength{\parindent}{0pt}
  \setlength{\parskip}{6pt plus 2pt}
  \thispagestyle{empty}
  
\pagestyle{empty}
{\fontsize{16}{20}\selectfont\bfseries Executive Summary: Stewarded Collaboration in OSS Development}\hfill \\
{\small\color{darkgray} Matthew Gaughan \textbullet{} Aaron Shaw \textbullet{} Darren Gergle \hfill \today}\\
{\small\color{darkgray} Northwestern University \hfill } \\
[-2pt]
\textcolor{accentpurple}{\rule{\linewidth}{1pt}}

\vspace{3pt}
\begin{small}
Many Free/Libre and Open Source Software (FLOSS) projects are \textit{stewarded} by an organization that leads the development of the project while using it in another product. These single-implementation stewards must balance the upstream development of the FLOSS project with the software product's implementation downstream. How do these stewardship arrangements shape collaboration dynamics between steward organizations and external contributors? Too much direct steward control may risk project sustainability if external stakeholders or their contributions are marginalized. At the same time, steward-affiliated contributors are accountable to priorities and deadlines set external to the FLOSS project. 

To investigate stewarded FLOSS development, we studied the Wikimedia Foundation's (WMF) stewardship of MediaWiki, the most popular wiki software. We focused on the relationship between the development of MediaWiki (the upstream FLOSS project) and the deployment of three features on Wikipedia (a downstream implementation of MediaWiki). 

We used quantitative methods to conduct comparative case analyses and employ repository mining, natural language processing, and a novel design-based supervised learning model to track feature deployments and relevant issue discussions. We find that external contributors authored the majority of commits to MediaWiki, while almost all development for Wikipedia features was completed by WMF affiliates. However, following those features' deployments on Wikipedia and other WMF projects, waves of external contributors would contribute upstream to MediaWiki, often requesting changes to functionality that only impacted user experience on Wikipedia. In other words, MediaWiki development activity centers around the WMF, its affiliates, and its downstream use in Wikipedia. At the same time, we find no evidence that MediaWiki's social hierarchy privileged the WMF. 
\end{small}
\begin{table}[htbp]
\centering
\renewcommand{\arraystretch}{1.2}
\begin{tabularx}{\textwidth}{@{}>{\raggedright\arraybackslash}p{0.58\textwidth} >{\raggedright\arraybackslash}p{0.40\textwidth}@{}}
\textbf{Finding} & \textbf{Implication} \\
\midrule

\textbf{1.} Stewards guide the development of project functionality that they use downstream, even if external contributors author the majority of other commits across the project.
&
\textit{Steward contributors can consolidate important functional areas of project work without dominating all project contributions.}
\\

\addlinespace[0.35em]
\textbf{2.} Downstream deployments by steward organizations can precede flurries of external contributions to the upstream project.
&
\textit{Single-implementation stewards can use downstream activity to influence the timing and focus of external contributions.}
\\

\addlinespace[0.35em]
\textbf{3.} Centralized project development by steward organizations does not necessarily entail hierarchical collaboration between steward affiliates and external contributors.
&
\textit{FLOSS collaboration mechanisms afford stakeholders different levels of influence across different types of project deliberation.}
\\
\end{tabularx}
\end{table}

\textcolor{accentpurple}{\rule{\linewidth}{1pt}}

\endgroup
\clearpage
\restoregeometry
 
\setcounter{page}{1}

\title{Stewarded Collaboration in Open Source Software Development}

\author{Matthew Gaughan}
\affiliation{%
  \institution{Northwestern University}
  \city{Evanston}
  \country{USA}}
\email{gaughan@u.northwestern.edu}

\author{Aaron Shaw}
\affiliation{%
  \institution{Northwestern University}
  \city{Evanston}
  \country{USA}}

\author{Darren Gergle}
\affiliation{%
  \institution{Northwestern University}
  \city{Evanston}
  \country{USA}}

\renewcommand{\shortauthors}{Gaughan, Shaw, Gergle}

\begin{abstract}
In Free/Libre and Open Source Software (FLOSS), many firms and nonprofits take responsibility for projects' development as organizational stewards. Prior work shows that when stewards exert direct control over project development work, they can undermine the project's contributor community and drive away volunteers. However, not all steward actions directly command project development. Single-implementation stewards control how and when the FLOSS library is deployed to users through their own downstream implementation of the focal FLOSS library. To better understand how this unique organizational model indirectly shapes project development, we examined the influence of single-implementation stewards' downstream feature deployments on upstream FLOSS collaboration. In a quantitative case analysis of contentious feature deployments within the Wikimedia Foundation's (WMF) stewardship of MediaWiki, we analyzed three types of contributor activity: code commits, issue tracking resolution, and developer communication. We found that Wikimedia deployments informed how and when non-WMF contributors supported MediaWiki, even as the WMF consolidated the upstream technical work for their downstream feature functionality. Despite this WMF centralization, we found no evidence of social hierarchy in project issue resolution and the communication of WMF and non-WMF contributors. From these findings, we offer five conceptual propositions to guide future research work and discuss implications for organizational stewardship, developer collaboration, and peer communication in FLOSS ecosystems.  
\end{abstract}

\maketitle

\section{Introduction}


In Free/Libre and Open Source Software (FLOSS), firms or nonprofits are increasingly taking responsibility for project maintenance, development, and collaboration. For many projects, organizational stewardship provides a path for financial and technical sustainability as the stewarding organization fills in the gaps of self-organized volunteer development. Across the variety of stewardship models, the steward employees often directly manage project maintenance through code contributions, steer project road-maps, and triage incoming bug reports. However, this division of work is fragile: steward dominance of project contributions, decision-making, and internal governance can undermine developer collaboration and repel the project's volunteer contributor community \cite{osborne_characterising_2025, li_systematic_2025, zhou_inflow_2016}. Given the importance of volunteer developer collaboration in FLOSS, stewards' control of project development is a growing body of literature in CSCW and empirical software engineering \cite{osborne_characterising_2025, li_systematic_2025, zhang_contributions_2026}.



However, not all steward actions directly coordinate the FLOSS project's development and governance. External actions such as advertising the project on social media \cite{fang_this_2022} or changing steward policies \cite{gamalielsson_sustainability_2014} can indirectly influence collaboration among project contributors. This may be especially true in the case of single-implementation projects. The single-implementation model describes a type of single-vendor stewardship \cite{riehle_single-vendor_2020} where the FLOSS steward leads project development in the service of their own downstream, end-user implementation of the focal FLOSS library. In single-implementation projects, the steward organization controls the user experience (UX) of new project functionality through the downstream dependency relationship. While some case studies have highlighted stewards' solicitation of external perspectives during feature decision-making processes \cite{osborne_characterising_2025, klug_they_2021}, there remains little prior insight into importance of this dependency relationship in upstream volunteer engagement and contributor collaboration. 
Given the increasing popularity of FLOSS stewardship \cite{germonprez_eight_2018, tridgell_stewardship_2025}, steward coordination of project development  has widespread implications for broader software ecosystems.

To study how indirect steward actions may influence contributor collaboration, we examine a single-implementation FLOSS project's upstream contributor activity during three feature deployments on a community-oriented stewards' downstream implementation. Strategically sampling for feature cases with the highest likelihood of downstream influence over upstream development, we selected three publicly contentious features in MediaWiki, the PHP wiki library that the Wikimedia Foundation (WMF) uses to build Wikipedia. Across Wikimedia feature deployments, we analyzed three distinct forms of FLOSS contributor activity: the rate and focus of technical contributions, the prioritization of issue tracking tickets, and the characterization of interpersonal discussion among project contributors. We found that non-WMF contributors engaged in upstream MediaWiki development depending on the timing and nature of downstream Wikimedia feature deployments. Additionally, the WMF consolidated MediaWiki development work for project functionality that was relevant to downstream features. Despite the WMF's influence over MediaWiki development, we find no evidence of status-based difference in the resolution of issue tickets or the linguistic registers of contributor discussions.

Our study suggest that single-implementation stewardship entails indirect mechanisms of steward control and developer coordination. Through their implementation's dependency relationship, single-implementation stewards are able to shape how and when external contributors engage in FLOSS development while minimizing project's social hierarchies. However, as organizational stewardship grows in popularity more research is necessary to understand the changing dynamics of FLOSS collaboration. From our case study comparisons, we offer five conceptual propositions for future research into single-implementation and community-oriented FLOSS stewardship.

\section{Background and Related Work}

\subsection{Single-Implementation FLOSS Stewardship}
\label{bg:sv-floss-stewardship}

Organizations such as firms or large non-profits are now responsible for the maintenance and development of many FLOSS projects. 
Though there are different models of FLOSS project stewardship, \footnote{Though there are many terms for this relationship such as ``company sponsorship'' \cite{west_contrasting_2005, stewart_impact_2006} or ``company-hosting' \cite{osborne_characterising_2025, li_systematic_2025}, we use the term organizational stewardship to emphasize that (1) not all stewards are companies and (2) there is a public-good responsibility with such development \cite{tridgell_stewardship_2025}.} the stewarding organization often assumes a central role in project commits and decisions. 
Single-vendor stewards are organizations who produce a derivative software product of their stewarded FLOSS library for their own commercial gain \cite{riehle_single-vendor_2020}. Riehle's definition of the single-vendor model defines projects in terms of their licensing and revenue streams \cite{riehle_single-vendor_2020}. However, many organizational stewards use their projects in implementations without clear commercial benefit. Stewards such as the Signal Foundation, the Freedom of the Press Foundation, and the Tor Project suggest that noncommercial, community-oriented missions do not prohibit FLOSS stewardship in the service of downstream organizational use. As such, we broaden the model of single-vendor stewardship to define \textit{single-implementation} stewardship, where the organizational steward maintains their FLOSS library for their own downstream end-user implementation. In most cases, the stewards' implementation is the most popular or widely-used implementation of the upstream FLOSS library. In this paper, we use implementation to describe a FLOSS library's use in derivative end-user software. Examples include an encryption protocol's implementation in messaging software or web framework's implementation in a web platform. The single-implementation model is found in Google's stewardship of Chromium and its implementation in Chrome, Apple's stewardship of WebKit and its implementation in Safari, and the Wikimedia Foundation's stewardship of MediaWiki and its implementation on Wikimedia platforms. As both the developer and a major user of the library, single-implementation stewards often dominate the authorship of project commits and centralize technical decision-making, developing the library towards their own use in the downstream product \cite{orucevic-alagic_network_2014, teixeira_collaboration_2014, zhang_chromium_2023}. 

The unique characteristic of the single-implementation model is the dependency relationship between the upstream library and the stewards' downstream implementation. Through this dependency, the steward organization how and when software changes are presented to the majority of library end-users. This is unique: in most FLOSS projects, developers do not control when their changes impact the experiences of users. Often, users themselves decide when new changes are presented: delaying software updates is a common approach to managing downstream changes \cite{malloy_quantifying_2017}. However, in single-implementation projects, the steward organization's implementation is often more popular than all other implementations, so the steward becomes the primary mediator of library user experience. Given that new contributors are often motivated by their attention to \cite{fang_this_2022} and own-use experiences\cite{gerosa_shifting_2021} of upstream library functionality,  stewards' implementation decisions may shape the motivations of prospective FLOSS contributors. 

Despite this unique organizational model, prior research has rarely examined the role of single-implementation stewards' downstream implementations in upstream development. In single-vendor stewardship, Riehle describes a symbiotic relationship between upstream FLOSS development and the derivative product: large downstream user-bases can support upstream bug-finding and development \cite{riehle_single-vendor_2020}. However, Riehle does not specify what downstream actions may facilitate or influence upstream development. In the single-implementation projects, we found only two prior studies which focus on the downstream dependency relationship: Zhang and Carpano's case study of Google's stewardship of Chromium \cite{zhang_chromium_2023} and Ko and Chilana's modeling of bug reports within Mozilla's stewardship of Firefox \cite{ko_how_2010}. In the Chromium study, the authors argue that through single-implementation stewardship, Google is afforded competitive advantages in Chrome's browser market \cite{zhang_chromium_2023}. While Zhang and Carpano discuss the market advantages of the single-implementation model, the authors do not focus on Chrome's impacts on Chromium development. Ko and Chilana's study of Firefox frames external upstream contributors as downstream end-users \cite{ko_how_2010}. However, the authors do not focus on specific downstream events, instead analyzing the behavioral patterns of general upstream development work \cite{ko_how_2010}. Further, both of these studies focus on commercial single-implementation stewardship. Community-oriented stewards may guide project development differently to ensure collaborative relationships with project communities. 

The importance of the single-implementation dependency relationship may be highlighted in the deployment of \textit{contentious downstream features}, where stewards change the downstream implementation's UX in a manner that some end-users may disagree with.
Prior research into proprietary platforms has found that contentious UX changes can provoke collective action among end-users \cite{devito_algorithms_2017} and that such a response may require specifically designed deployment processes to mitigate \cite{sedley_minimizing_2013}. Although work has studied the impacts of controversial steward decisions \cite{gamalielsson_sustainability_2014, zhou_how_2020} and disagreement \cite{filippova_mudslinging_2015, filippova_effects_2016} in FLOSS development, we do not know of any empirical studies which have focused on the potential impacts of downstream single-implementation decisions on upstream development. This tension may be pronounced in community-oriented stewards, who are ostensibly invested in harmonious collaboration with end-user and contributor communities. 

\subsection{Collaboration in Stewarded FLOSS Development}

Managing developer collaboration is a primary challenge for any large FLOSS project. FLOSS projects often use collaboration processes \cite{crowston_freelibre_2012}, such as feature road-maps \cite{klug_they_2021}, code review \cite{li_opportunities_2022}, and issue triage \cite{arya_analysis_2019}. All of these processes enable different types of transparency and accessibility, often in ways that reflect the ``participation architecture'' within projects \cite{west_role_2008}. Participation architecture describes the structure of opportunities extended to potential contributors; transparency offers insight into production while accessibility offers influence over activity \cite{west_role_2008}. Both characteristics shape the recruitment and retention of contributing developers \cite{qiu_signals_2019, feng_addressing_2025}. For example, a project may publish their technical road map and provide detailed rationales in their issue triage, making their decision-making transparent and engaging to prospective contributors. Nevertheless, if first-time commit contributors' pull-requests are always rejected, the project is inaccessible and prospective developers may not return for subsequent contributions. 

With a central role in project development and organization, balancing transparency and accessibility is a difficult problem for FLOSS stewards \cite{osborne_characterising_2025}. Prior work has found that in large FLOSS projects with commercial involvement, paid developers account for more commits and lines of code than volunteer developers \cite{osborne_characterising_2025, zhang_contributions_2026}. As such, technical contributions may be less accessible to external contributors and may lead volunteers to hold negative views of their paid counterparts \cite{zhang_contributions_2026}. These negative perceptions can lead to conflict within developer collaboration, which often limits project productivity \cite{wurzel_goncalves_interpersonal_2022}. While firm stewards may accept this collaboration tradeoff in response for greater project control, community-oriented stewards must balance the wants of external community-members with project development responsibilities. 

Managing external collaboration is especially important in single-implementation stewardship. Prior work has established that across all project development, steward affiliated contributors often author more project commits than in other types of FLOSS stewardship \cite{osborne_characterising_2025, orucevic-alagic_network_2014, teixeira_collaboration_2014, zhang_chromium_2023}. This limits project accessibility to external contributors \cite{zhou_inflow_2016, zhang_companies_2021}. In projects where external contributors are marginalized or in conflict with the steward organization, external contributors may leave the project entirely \cite{gamalielsson_sustainability_2014}. While external contributors are often peripheral to development efforts \cite{li_systematic_2025}, peripheral contributions remain critical to code maintenance \cite{barcomb_managing_2022, barcomb_uncovering_2020}. Given the potential repercussions of steward consolidation, we know little about the specific domain areas that stewards often control; single-implementation FLOSS projects are often large and technically complex code bases. Such details would provide insight into the specific ways that single-implementation stewards manage developer collaboration. 

\subsection{Peer Communication in FLOSS Collaboration}

Collaborative discussion plays a critical role in FLOSS development. Code reviews \cite{li_opportunities_2022, wurzel_goncalves_interpersonal_2022}, documentation \cite{dagenais_creating_2010}, and project road maps \cite{bogart_when_2021} are all processes negotiated through contributor discussion. When project development is contentious, contributors mediate decisions and conflict through project message boards and group chats \cite{filippova_mudslinging_2015}. With the recent popularity of unified repository hosting platforms such as GitHub, many of these discussions have been centralized to the project's issue tracking system (ITS) \cite{arya_analysis_2019}. Work issues are natural-language requests for changes to software functionality, such as bug reports or feature requests. As such, ITSs are a primary site of work collaboration for project stakeholders and developers \cite{bertram_communication_2010, gousios_work_2016, wang_when_2023}. Similar to code pull-requests, a privileged contributor reviews, prioritizes, and closes filed issues within most ITSs. In many stewarded FLOSS projects, these reviewers are affiliated with the steward organization \cite{osborne_characterising_2025, zhou_inflow_2016}. Like other types of FLOSS collaboration, ITS conversations between can be lengthy, emotionally-charged deliberations on the project's technical direction \cite{destefanis_measuring_2018, arya_analysis_2019}.

This focus on FLOSS communication builds on prior findings highlighting the importance of interpersonal communication in organizations. Weber's early definition of organizational hierarchy defines hierarchical working relationships in terms of one individual's adherence to the orders and communication of another \cite{weber_max_1946}. A key aspect of organizational structure can be defined by which members get to deliberate decisions and which get to make them\cite{freeland_problems_2018, turco_conversational_2016}. Organizational structure along these lines can impact communicative pragmatics such as style and functional intent \cite{ervin-tripp_analysis_1964, gumperz_discourse_1982, biber_register_2009, frey_effective_2023}. These relationships shape conversational content and can form a specific linguistic \textit{register} \cite{biber_register_2009, goulart_linguistic_2020}. Although online communication has diminished organizational boundaries \cite{hinds_communication_1995, orlikowski_10_2008}, prior work has found that linguistic registers persist across these modalities \cite{orlikowski_genre_1994, waldvogel_greetings_2007}. 

Recent work has identified the prevalence of linguistic registers within FLOSS ITS discussions and contributor conversations. FLOSS speakers in different cliques use politeness differently when seeking responses \cite{burke_mind_2008}. Socially privileged contributors in the Linux Kernel regularly omit key information that is required for all contributors \cite{tan_how_2019}.  In the most recent studies on the subject, Han et al. initially found little difference in the linguistic patterns of elite and non-elite FLOSS contributors within ITSs \cite{han_cross-status_2023}. However, a more recent paper by the same authors suggests that project social status correlates to distinct linguistic patterns that prevail across different development contexts \cite{han_characterizing_2024}. This led the authors to speculate whether communicative difference in FLOSS was a function of social status or the functional roles that contributors assume within the project. Given the importance of collaborative discussion to community-oriented stewards, further insight into the key factors in project communication is needed to advance understanding into the organizational and sociolinguistic dynamics within FLOSS development. 

\section{Study Design and Methods}

To characterize potential indirect steward influence in FLOSS collaboration, we designed a quantitative case analysis of three contentious downstream feature deployments in a community-oriented single-implementation stewarded FLOSS project. To compare multiple facets of FLOSS contribution activity across the feature cases, we analyze upstream project commit contributions, ITS tickets, and developer ITS discussions. Given our interest in whether external steward actions can influence internal project collaboration, we intentionally selected features which were publicly contentious to increase the likelihood of upstream engagement. Our research is organized around the following three research questions: 
\begin{itemize}
    \item \textbf{RQ1}: In a single-implementation project, how do contentious downstream feature deployments shape commit activity and issue tracking collaboration in upstream FLOSS development?
    \item \textbf{RQ2}: In a single-implementation issue tracking system, are steward-created issues prioritized over externally-created issues?
    \item \textbf{RQ3}: What are the differences in how steward affiliates and external contributors communicate within feature issue discussions?
\end{itemize}

We use multiple analytical approaches to answer each research question. For clarity and length, we describe our methodological reasoning in the main text of this paper and describe details of our implementation in Appendix \ref{appendix:dsl-methods}.

\subsection{Empirical Setting}
\label{subsubsection:c-selection}

We selected MediaWiki as the single-implementation project for our study.  Created in 2001 to support the development of Wikipedia, MediaWiki is a PHP library used to build wiki websites. The project is now stewarded by the WMF, the non-profit organization created to sustain and support the Wikimedia projects including, most famously, Wikipedia. This fits the single-implementation definition as the WMF explicitly stewards MediaWiki in service of its own downstream implementation in Wikimedia projects.\footnote{\href{https://www.mediawiki.org/wiki/Manual:What_is_MediaWiki}{\textit{MediaWiki.org Manual: What is MediaWiki?}}} However, MediaWiki is also used in thousands of other wikis, such as popular websites Fandom (formerly Wikia,) wikiHow, and Ballotpedia. 

We chose MediaWiki as our research setting for three reasons: Wikimedia's extensive user communities, the WMF's data availability, and public outcry surrounding past Wikimedia feature deployments. First, there are a variety of large, engaged end-user communities in Wikimedia. The WMF is explicitly concerned with supporting these project communities and collaborating with user groups as peer stakeholders. Second, the public availability of Wikimedia user conversations on wiki talk pages, forums, and public mailing lists supports detailed feature characterization and analysis. As prior work has suggested that end-users may respond to contentious feature deployments by contributing upstream (Section \ref{bg:sv-floss-stewardship}), we established feature contentiousness by reading community responses on the wikitech-l mailing list and Village Pump discussions. This strategic, non-random sampling allows us to focus on deployments where our phenomena of interest --- downstream event influence over upstream FLOSS software development --- is likely to be observed \cite{eisenhardt_what_2021}. 

\begin{table}[t]
\centering
\small
\caption{Summary information of the three selected Wikimedia feature deployments: \textit{VisualEditor}, \textit{HTTPS-login}, and \textit{HTTP-deprecation}. Case details are grouped by Feature Characteristics, Development Process, and Phabricator Issue Metadata. Notable differences include the varying feature types, final outcomes, and duration of public deployments. Feature case starts are explained in Section \ref{sec:limitations}.}

\begin{tabular}{|l c c c|}
\hline
& \textbf{VisualEditor} & \textbf{HTTPS-login} & \textbf{HTTP-deprecation} \\ \hline\hline
\textbf{Feature Characteristics} &&&\\
Type & GUI Update & Encryption & Encryption \\
Origin & New & Existing-default & Deprecation \\ 
Motivation & Accessibility & Security & Security \\ 
Parent WMF Team & Editing/VisualEditor & Operations & Operations  \\ 
\texttt{core} changes? & Yes & Yes & Yes \\
User impact & Novel editing GUI & HTTPS-default auth. & HSTS access \\  
Wiki Language Editions Impacted & en & zh,fa & zh,fa \\
Final outcome & Partial rollback & Default & Default  \\ \hline
\textbf{Deployment Process} &&&\\
Duration (months) & 8 & 22 & 23  \\ 
Opt-out deployment date & 07-01-2013 & 08-28-2013 & 07-02-2015 \\ 
Opt-in testing & -7 and -2.5 months & -21 months & -22 months \\ 
Feature case start & -7 months & -21 months & -19 months \\ 
Deployment announcement & -4 weeks & -4 weeks & -3 weeks  \\ 
\hline
\textbf{Phabricator Metadata} &&&\\
Tasks & 1940  & 464 & 722  \\ 
Total Task Comments & 11662 & 3635 & 6604  \\ 
External Task Authors & 345 & 230 & 336  \\ 
WMF-affiliated Task Authors  & 71  & 53  &  85 \\ 
\hline
\end{tabular}
\label{tab:feat-comparison}
\end{table}

\subsubsection{Features} 
\label{subsubsection:c-presentation}
We identified three Wikimedia feature deployments for our analysis: \textit{VisualEditor}, \textit{HTTPS-login}, and \textit{HTTP-deprecation}. All three feature deployments upset populations of Wikimedia end-users. Details regarding deployment timelines can be found in Appendix \ref{appendix:deployment-timelines}. A presentation of key attributes of the selected features appears in Table \ref{tab:feat-comparison}. We characterize each feature deployment in greater depth below. 

\textit{VisualEditor} is a graphical user interface (GUI) for editing wikitext, the markup language for MediaWiki. The project was led by the WMF Editing Team and Wikia (now Fandom). \textit{VisualEditor} was publicly deployed for opt-in testing twice: first to English Wikipedia, then to several other large Wikipedia language editions.\footnote{\textit{VisualEditor} was tested on English Wikipedia 7 months before its opt-out deployment on December 11, 2012. The feature was deployed to to Arabic, Chinese, Dutch, French, German, Hebrew, Hindi, Italian, Japanese, Korean, Polish, Russian, Spanish and Swedish Wikipedias 2.5 months before its deployment on April 25, 2013.} \textit{VisualEditor} was deployed as the default editing GUI on English Wikipedia on July 1, 2013, and on other language editions in the days that followed. Upon release, long-tenured Wikipedia editors were upset that VisualEditor facilitated edits that contained wikitext that did not compile \cite{osman_wikipedia_2015}. Following this backlash, a non-WMF Wikipedia administrator reverted the feature to opt-in status on September 25, 2013. 

\textit{HTTPS-login} required HTTPS networking for all logged-in users on all Wikimedia sites. Logging in via HTTPS was an opt-in configuration since October 3, 2011 \cite{lane_future_2013}. After the announcement of \textit{HTTPS-login}'s opt-out deployment, contributors in China and Iran rallied against the feature. At the time, these countries blocked all HTTPS access to Wikimedia sites\footnote{\href{https://meta.wikimedia.org/wiki/HTTPS/Persian_Wikipedia_stance}{Meta-Wiki/HTTPS/Persian Wikipedia stance}} The deployment was subsequently delayed by a week.  On August 28, 2013, HTTPS became the default connection protocol for logged in users outside of Iran and China. 

\textit{HTTP-deprecation} removed all remaining HTTP functionality on Wikimedia platforms and deployed HTTP Strict Transport Security (HSTS). This mandated HTTPS communication for all users, regardless of login status. Given that this deprecation of existing functionality follows \textit{HTTPS-login}'s novel functionality,we treat the \textit{HTTPS-login} feature as \textit{HTTP-deprecation}'s opt-in testing date (August 28, 2013). Similar to the \textit{HTTPS-login} case, users in Iran and China voiced their opposition. However, by this deployment, user access to Chinese-language Wikipedia was blocked entirely in China \cite{foundation_wikimedia_2019}. Platform deprecation of HTTP support was not delayed and, unlike \textit{HTTPS-login}, there was no geographic exception. \textit{HTTP-deprecation} was deployed July 2, 2015. 

\subsection{Data Collection}
To study the development of upstream MediaWiki libraries, we collected project collaboration data through the primary ITS system (Phabricator) and the MediaWiki repositories.
\footnote{Our data and code are available on the Harvard Dataverse at \href{https://dataverse.harvard.edu/dataset.xhtml?persistentId=doi:10.7910/DVN/OE53HN}{https://dataverse.harvard.edu/dataset.xhtml?persistentId= doi:10.7910/DVN/OE53HN}.}

\subsubsection{Phabricator Data}
\label{subsubsection: phabricator-data}
The WMF's Phabricator instance is the primary ITS for MediaWiki and all other WMF technical work. We used key-term searches to collect 3,126 Phabricator Tasks containing 21,901 discussion comments across the three feature cases. Further details on our key-term queries and data cleaning can be found in Appendix \ref{appendix:phabricator-sampling}.

\subsubsection{Commit and Code Review Data}
We collected the full git histories for the \texttt{main} branches of two of the distributed code repositories: the central MediaWiki library \texttt{mediawiki/core} and the library that \textit{VisualEditor} was developed in, \texttt{extensions/visualeditor}.\footnote{ Contributions related to the \textit{HTTPS-login} and \textit{HTTP-deprecation} cases were made to the central \texttt{mediawiki/core} library.} 



\subsubsection{Identifying Organizational Affiliation}

To compare contribution activity between contributor populations, we identified WMF-affiliated and external contributors across Phabricator and commit data. We present our methods for identifying contributors' organizational affiliations in Appendix \ref{appendix:org-affil}.

\subsection{Time-to-Resolution Survival Modeling}

To evaluate whether or not WMF contributors' Phabricator Tasks were prioritized over external contributors' during MediaWiki development, we fit survival models to identify key factors in Tasks' closure and resolution. We first used Cox proportional-hazards models. A Cox proportional-hazards model is a type of survival model that is commonly used to analyze software issues' time-to-closure \cite{champion_underproduction_2021, abou_khalil_longitudinal_2019, therneau_cox_2000}. To ensure robustness, we fit two Cox models: one using any Task closure as the outcome variable $t$ and one which only used Task resolution as the outcome variable $t$. In both models, we followed \cite{champion_underproduction_2021} by including all open ITS tickets as data where the event has not occurred. In our Cox models, we sought to identify the role that the Task author's WMF affiliation ($AuthorAffil$) and the comment's relative week to feature deployment ($W$) play in the time to Task resolution. Baseline hazards are stratified by feature case ($Case$) and triaged priority label ($Priority$). Although the speed of Task resolution is highly correlated with priority label (Table \ref{tab:cox-priority}  in Appendix \ref{appendix:survival-results}), the priority variable violated the proportional hazards assumption in affiliation modeling. The affiliation effect is allowed to vary by priority. The set of covariates in our hazard model is defined in Equation \ref{eq:covariate-set} and the hazard model is presented in Equation \ref{eq:cox-spec}. We validated that our Cox models satisfied the proportional hazards assumption by testing for correlation between each variable's scaled Schoenfeld residuals and Kaplan–Meier-transformed time \cite{therneau_testing_2000}.

\begin{equation}
\label{eq:covariate-set}
Z_i \;=\;
\left\{
  W_i,\;
  AuthorAffil_i
\right\},
\qquad
\text{strata } s_i = (C_i, P_i)
\end{equation}

\begin{equation}
\label{eq:cox-spec}
\lambda_{s}(t \mid Z_i) \;=\; \lambda_{0,s}(t)\,
\exp\!\Big(
  \beta_1 W_i
  + \beta_2 AuthorAffil_i
  + \sum_{p \neq \text{Medium}} \gamma_p \, AuthorAffil_i \,\mathbf{1}[P_i = p]
\Big)
\end{equation}

To describe Task closure without model assumptions, we estimated Kaplan–Meier survival curves separately for each combination of feature case and Task author affiliation (Table \ref{tab:km-median-by-source-wmf} in Appendix \ref{appendix:survival-results}).

\subsection{Conversational Analysis}

To analyze communication between WMF affiliates and external contributors,  we examined Phabricator discussions' conversational registers, linguistic style, and semantic content.

\subsubsection{Conversational Registers}

We used the sociolinguistic frame of linguistic \textit{registers} to organize communicative analysis \cite{biber_register_2009}. This theory argues that linguistic patterns are contingent on speakers' social status, relationship with interlocutors, and functional intent \cite{biber_register_2009}. To define Phabricator registers, we looked at different conversational dynamics and organizational roles. First, we grouped comments that likely were written with similar functional intent of Task resolution: all comments made by the Task author prior to the Task's resolution. We define this set of comments as Task \texttt{requests}.\footnote{If the Task is unresolved, then \texttt{requests} defines all comments made by the Task Author.} As we are primarily interested in linguistic differences between different contributor populations, this isolates potential functional variation across comments. Second, we compared the comment activity of WMF affiliates and external contributors. Prior work has shown that steward affiliates often assume privileged roles in project development \cite{osborne_characterising_2025, zhang_companies_2021} and that socially privileged contributors communicate differently than peers \cite{han_characterizing_2024, han_cross-status_2023}. Finally, we examined whether comment authors were replying to a Task they had created themselves or whether they were replying to a Task created by someone else. 

\subsubsection{Linguistic Style Analysis}

Following the approach of prior work on FLOSS conversational style \cite{han_cross-status_2023, han_characterizing_2024}, we measured ITS comments' style with computational feature measures. We used \texttt{BiberPlus}, a Python toolikit that counts the prevalence of 96 text features derived from Biber's metrics of linguistic style \cite{biber_complexity_1992, alkiek_neurobiber_2025}, and principal-component analysis (PCA). Following our manual analysis of generated principal components (PC), we focused on the four stylistic dimensions of: lengthy discussion to brief updates (PC1); a proxy measurement of sentence length (PC2); expressive, first person comments to dry, third person statements (PC3); and technical jargon to non-technical observations (PC4). More details about our stylistic measurements are presented in Appendix \ref{appendix:style-measures}.

\subsubsection{ITS Information Labels}
\label{subsub:machine-tagging}

To analyze the content of Phabricator comments, we used both expert human coders and an LLM to label conversational topics. Across all 21,902 comments in our data set, we used Arya et al.'s \cite{arya_analysis_2019} typology of information types in FLOSS ITS systems, which identifies 16 distinct types of information used in ITS sentences. Described in Appendix \ref{appendix:label-typology}, we grouped the 16 information types into three high-level conversational topics: \textit{existent problems} (EP), \textit{solutions} (SOL), and \textit{record-keeping} (RK).  Following Arya et al.'s label aggregation strategy \cite{arya_analysis_2019}, we grouped labels into comment- and discussion-level proportions. 

To generate gold-standard labels, four research assistants manually applied the information labels to a sample of Task comments. We provide details on our human coding protocol in Appendix \ref{appendix:gs-label-method}. The Krippendorf's $\alpha$ scores for comment-level annotations were 0.78 for \textit{EP}, 0.77 for \textit{SOL}, and 0.72 for \textit{RK}. Following this initial coder agreement, the fourth expert coder acted as a tie-breaker for comments where prior coders disagreed.

Following the gold-standard annotation, we used an LLM to label all 21,902 comments in our data set. We describe our LLM-coding in Appendix \ref{appendix:llm-labels}. The Krippendorf's $\alpha$ scores between the gold-standard annotations and the LLM-generated annotations were 0.68 for \textit{EP}, 0.32 for \textit{SOL}, and 0.51 for \textit{RK}. Given these low agreement alphas and asymmetric error within our LLM-generated annotations, we used bias-correction methods in subsequent analysis (Section \ref{subsection: dsl}).

\subsubsection{Post-hoc Bias-Correction for Task Comment Content}
\label{subsection: dsl}

We used post-hoc label bias-correction to strengthen the validity of our LLM-generated ITS annotations. The LLM-annotations that we described above contain nonrandom, unknown errors that would subsequently propagate into any downstream modeling \cite{egami_using_2023}. We use Design-based Supervised Learning (DSL) \cite{egami_using_2023} when including our LLM-generated labels in subsequent analysis. 



Specifically, we used DSL to model what types of information contributors were focusing on within Phabricator discussions. 
A formal explanation of how we used DSL to bias-correct our annotated labels can be found in Appendix \ref{appendix:dsl-formalization}. 
To compare contributor populations, we modeled topic label proportions with respect to author affiliation ($AuthorAffil$) and feature ($C$) case. For a given topic's proportion for each comment ($\tilde{EP}$, $\tilde{SOL}$, $\tilde{RK}$), we estimated whether the comment author also created the parent Task ($TaskAuthor$), the Task's priority label ($P$) whether the comment was created after that feature's deployment date ($createdAfter$, $W$), and the index of the comment in the Task discussion ($I$).\footnote{The case-author-task structure of our Phabricator data would also justify a mixed-effects modeling approach. However, as of September 2026, the \texttt{dsl} R package does not support hierarchical modeling. Developing such functionality exceeded the scope of the current project.} The DSL linear regression formula for $\tilde{EP}$ is shown in Equation \ref{eq:ep-proportion}; this model form was also fit for \textit{SOL} and \textit{RK} semantic categories. 

\begin{equation} \label{eq:ep-proportion}
\tilde{EP} \sim \beta_1C + \beta_2P + \beta_3I + \beta_4(AuthorAffil \times TaskAuthor) + \beta_5(W \times createdAfter)
\end{equation}

For both models, each $\beta_k$ can be decomposed into its constituent true effect $\gamma_k$ and error $u_k$. 

\section{Results}

\subsection{RQ1: In a single-implementation project, how do contentious downstream feature deployments shape commit activity and issue tracking collaboration in upstream FLOSS development?}
\label{subsection:rq1}

Across all three of our feature cases, we found that the WMF assumed a primary role in upstream feature development. We observed this trend across both commit and ITS data, even as affiliates authored the minority of general commits to MediaWiki during the same time period. At the same time, downstream Wikimedia deployments were often immediately followed by waves of MediaWiki contributions from new, external contributors. Both WMF consolidation of development work and the influx of external contributors following downstream feature deployments were most pronounced in \textit{VisualEditor}.

\begin{figure}[t!]
    \centering
        \includegraphics[width=\linewidth]{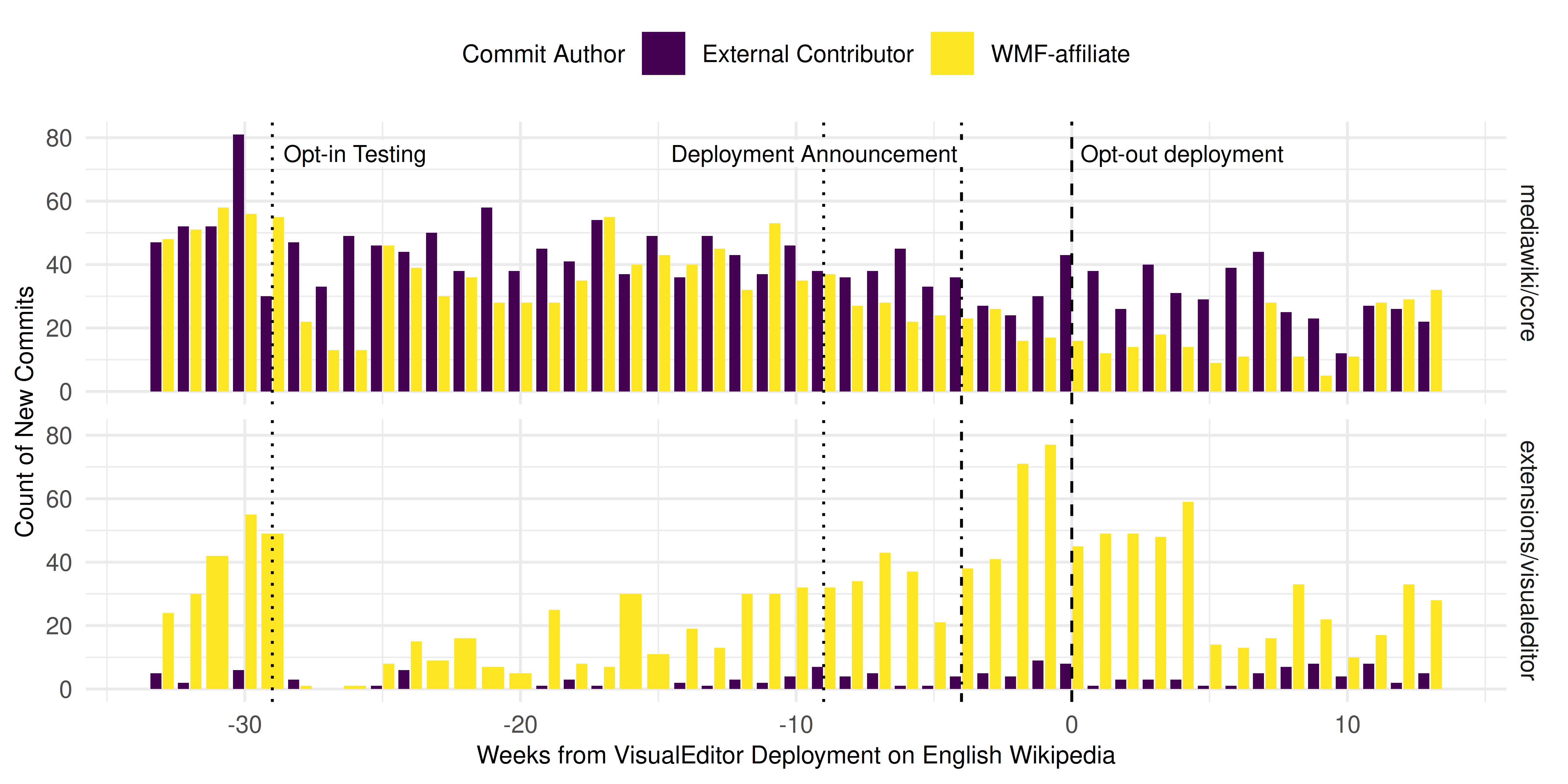}
        \caption{Weekly count of commits by contributor affiliation for the duration of \textit{VisualEditor}'s Wikimedia deployment. Faceted by repository, we can see that \texttt{extensions/visualeditor} experienced pre-deployment spikes in commits by WMF affiliates before the first opt-in deployment and the \textit{VisualEditor} opt-out deployment. We see no such spikes within \texttt{mediawiki/core}. Additionally, the WMF authored the vast majority of commits to \texttt{visualeditor} during the feature's deployment while authoring a minority of commits to \texttt{core} during the same time period.} 
        \Description{Bar plot showing the count of new commits for each week of the \textit{VisualEditor} feature deployment, comparing commits to \texttt{mediawiki/core} and \texttt{extensions/visualeditor}. We can see that \texttt{extensions/visualeditor} experienced pre-deployment spikes in commits by WMF affiliates before the first opt-in deployment and the \textit{VisualEditor} opt-out deployment. We see no such spikes within \texttt{mediawiki/core}. Additionally, the WMF authored the vast majority of commits to \texttt{visualeditor} during the feature's deployment while authoring a minority of commits to \texttt{core} during the same time period. }
        \label{fig:ve_commits_created}
    \end{figure}

Across all three features, the WMF authored a larger share of feature-relevant commits to MediaWiki than they did to the project more broadly. We identified 184 commits to \texttt{mediawiki/core} whose author referenced a case's feature deployment in its message. In \textit{VisualEditor} and \textit{HTTPS-login}, the WMF authored the majority of these feature-relevant commits, contributing 90\% (9/10) and 66\% (73/111) of the commits, respectively. In \textit{HTTP-deprecation}, the WMF contributed 47\% (30/63) of commits. This authorship for feature-specific work is higher than that for general MediaWiki work. Out of the 11,712 non-bot commits made to \texttt{core} between between November 11, 2012 (30 days prior to \textit{VisualEditor}'s opt-in testing announcement) to September 30, 2015 (90 days after HTTP-deprecation was deployed) WMF affiliates authored 42.0\% (n=4915) of commits, Wikia contributors authored two commits, and external contributors authored 58.0\% (n=6795) of commits. This contrast is exemplified when comparing commits to \textit{VisualEditor}'s implementation library \texttt{extensions/visualeditor} and general commits to \texttt{mediawiki/core} during the same time period. As shown in Figure \ref{fig:ve_commits_created}, at the same time that the WMF was authoring the minority of commits to \texttt{core}, they were responsible for 91.2\% (1394/1528) of commits to \textit{VisualEditor}. In MediaWiki, the WMF's consolidation of upstream commits was contingent on the relevance of the focal functionality to downstream Wikimedia features.

\begin{figure}[t!]
    \centering
        \includegraphics[width=\linewidth]{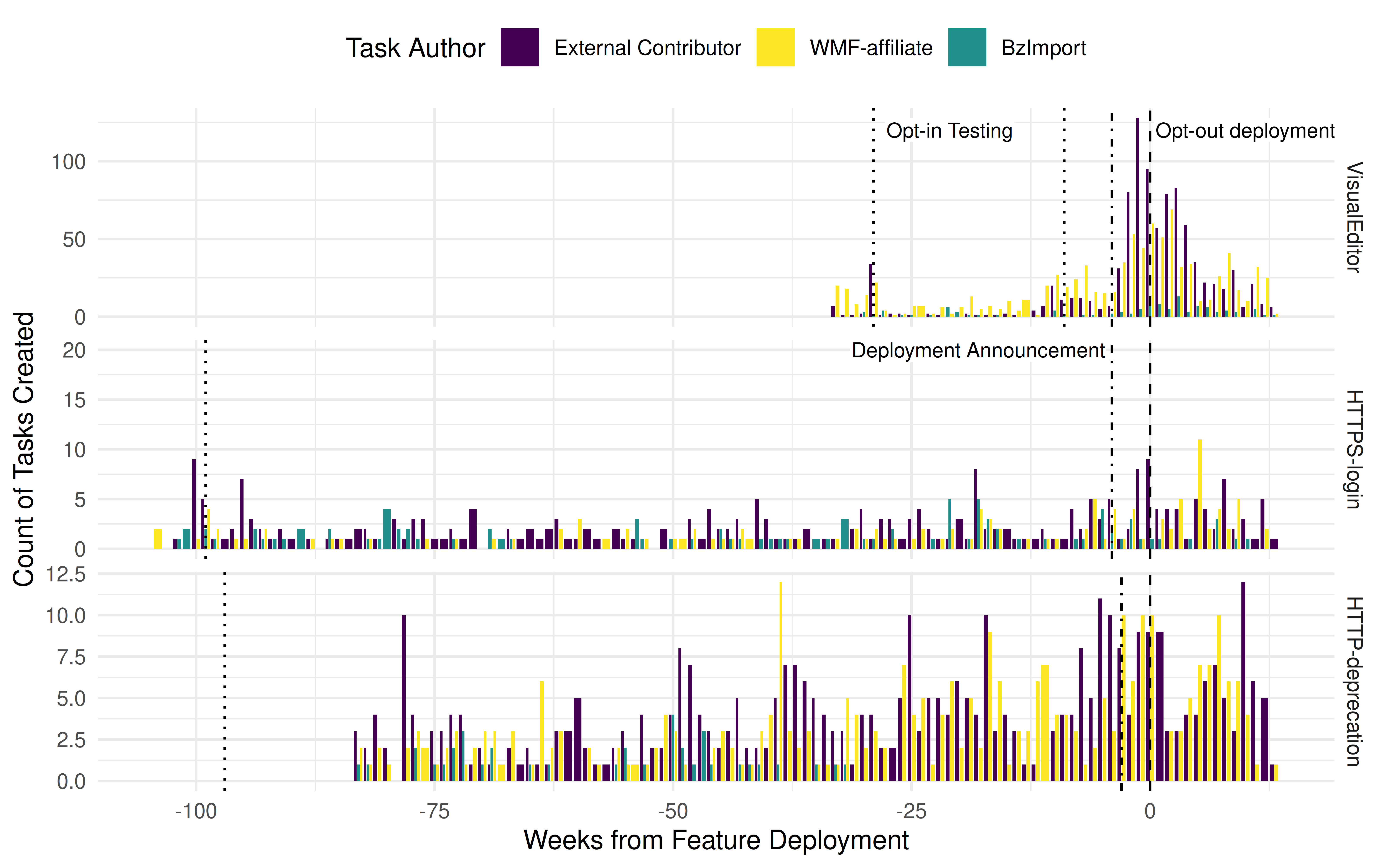}
        \caption{Plot of new Phabricator Tasks created by week. Weeks are indexed relative to each case's feature deployment date. Colors correspond to the task author's affiliation with the WMF: teal tasks are those imported by the Bugzilla import bot. In both \textit{VisualEditor} and \textit{HTTPS-login}, there is a local maximum of new task creation immediately after the features' opt-out announcement; in \textit{VisualEditor}, this spike is also the case maximum.} 
        \Description{Faceted bar plot presenting the number of new Phabricator Tasks created every week, for each of the three feature deployments (\textit{VisualEditor}, \textit{HTTPS-login}, and \textit{HTTP-deprecation). In both \textit{VisualEditor} and \textit{HTTPS-login}, there is a local maximum of new task creation immediately preceding the features' opt-out deployments; in \textit{VisualEditor}, this spike is also the case maximum. In \textit{VisualEditor}, external contributors create far more Tasks than WMF-affiliates surrounding the feature's deployment. There is no such between-population difference for the other two feature cases.  }}
        \label{fig:new_tasks}
    \end{figure}

In \textit{VisualEditor} and \textit{HTTPS-login}, the WMF's consolidation of feature-relevant development work was simultaneous with increased waves of feature-relevant ITS Tasks created by external contributors. Across two of the three cases, the number of WMF- and externally-created ITS Tasks spiked in the weeks following the feature's opt-out announcement (Figure \ref{fig:new_tasks}). In the \textit{VisualEditor} deployment, 353\% more Tasks were created in the eight weeks following the deployment's announcement (n=946) than in the eight weeks prior (n=268). Comparing the same time span in the \textit{HTTPS-login} deployment, we observed a 78\% (from n=38 to n=68) increase in new Tasks following the announcement of the feature's deployment. Despite these similar waves of new Tasks, the \textit{VisualEditor} deployment preceded more new, external contributions. In that case, external, first-time Task contributions more than doubled (n=39 in the two months prior to deployment announcement, n=83 in the two months after,); whereas \textit{HTTPS-login} did not experience a meaningful change in similar contributions (n=10 in before announcement, n=12 after). 


\subsection{RQ2: In a single-implementation issue tracking system, are steward-created issues prioritized over externally-created issues?}
\label{results:task-resolution}

\begin{figure}[t!]
    \centering
        \includegraphics[width=\linewidth]{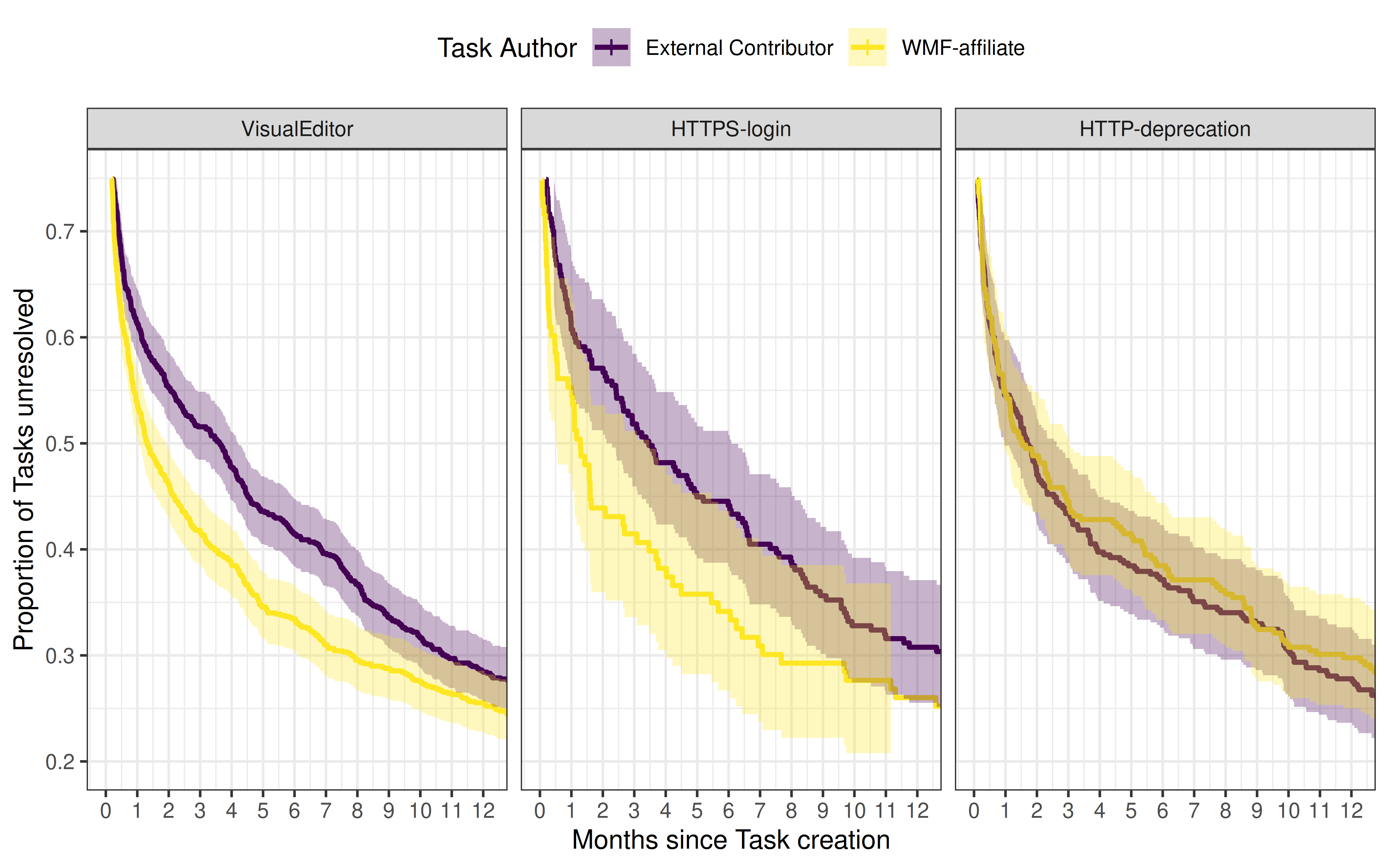}
        \caption{Kaplan-Meier survival plot of Phabricator Tasks' time-to-resolution in months, faceted by feature deployment case. Within each case, survival curves are identified by the affiliation status of their author. In \textit{VisualEditor}, WMF affiliates' Tasks are resolved faster than external contributors'. However, this may be attributable to WMF's larger share of high-priority Tasks in \textit{VisualEditor}.} 
        \Description{Kaplan-Meier survival plot of Phabricator Tasks' time-to-resolution in months, faceted by the three feature deployment case. Within each case, survival curves are identified by the affiliation status of their author. In the \textit{VisualEditor} case, WMF affiliates' Tasks are resolved faster than external contributors'. While the \textit{HTTPS-login} case also shows that the WMF-affiliates' survival curve is inside of that of external contributors', this difference is not statistically significant and the concfidence intervals for both curves overlap.}
        \label{fig:km-curves}
    \end{figure}


In our Cox proportional-hazard models, we found no significant relationship between Task authors' affiliation with the WMF and the speed with which Tasks were closed. We will report the results of the closure survival model in the main text for simplicity.\footnote{Coefficient directions and effect sizes held for both the closure survival model (Table \ref{tab:cox-closure} in Appendix \ref{appendix:survival-results}) and the resolution survival model (Table \ref{tab:cox-resolution} in Appendix \ref{appendix:survival-results}).} The only significant relationship that we found in Task closure was the timing of the Task's creation. For every week later in the feature deployment that a Task was created, there was a 0.4\% lower hazard of closure (HR = 0.996, 95\% CI [0.994, 0.997]). We found no significant effect for Task authors' general affiliation with the WMF (HR = 0.085, 95\% CI [0.942, 1.259]), nor did we find any significant effect of WMF affiliation within specific priority labels. Our full model results can be found in Appendix \ref{appendix:survival-results}.

However, our Kaplain-Meier model shows that WMF-created Tasks were resolved faster than externally-created Tasks in the \textit{VisualEditor} case. This is shown in Figure \ref{fig:km-curves} and Table \ref{tab:km-median-by-source-wmf} in Appendix \ref{appendix:survival-results}. In \textit{VisualEditor}, the median survival time for WMF affiliates' Tasks was 39.3 days (95\% CI[74.2 125.9]), external contributors' median survival time was 108.7 days (95\% CI[31.7 56.7]).  A log-rank test further confirms this between-contributor difference ($X^2= 5.9$; $p=0.02$). In the other two cases, we found no significant differentiation between contributors' Task resolution. Further analysis shows that in the \textit{VisualEditor} case, WMF affiliates Tasks were triaged to higher priority labels than external contributors. As presented in Table \ref{tab:task-priorities} in Appendix \ref{appendix:outcome-tables}, 37.6 \% (n=337) of WMF created Tasks were labeled with ``Unbreak Now!'' or ``High'' triage priorities while only 27.1\% (n=252) of externally-created Tasks received the same prioritization. This triage pattern is notable given priority labels' importance in Task closure (Table \ref{tab:cox-priority} in Appendix \ref{appendix:survival-results}): Tasks triaged as more severe are closed faster than those triaged with low severity.

\begin{figure}[t!]
    \centering
        \includegraphics[width=\linewidth]{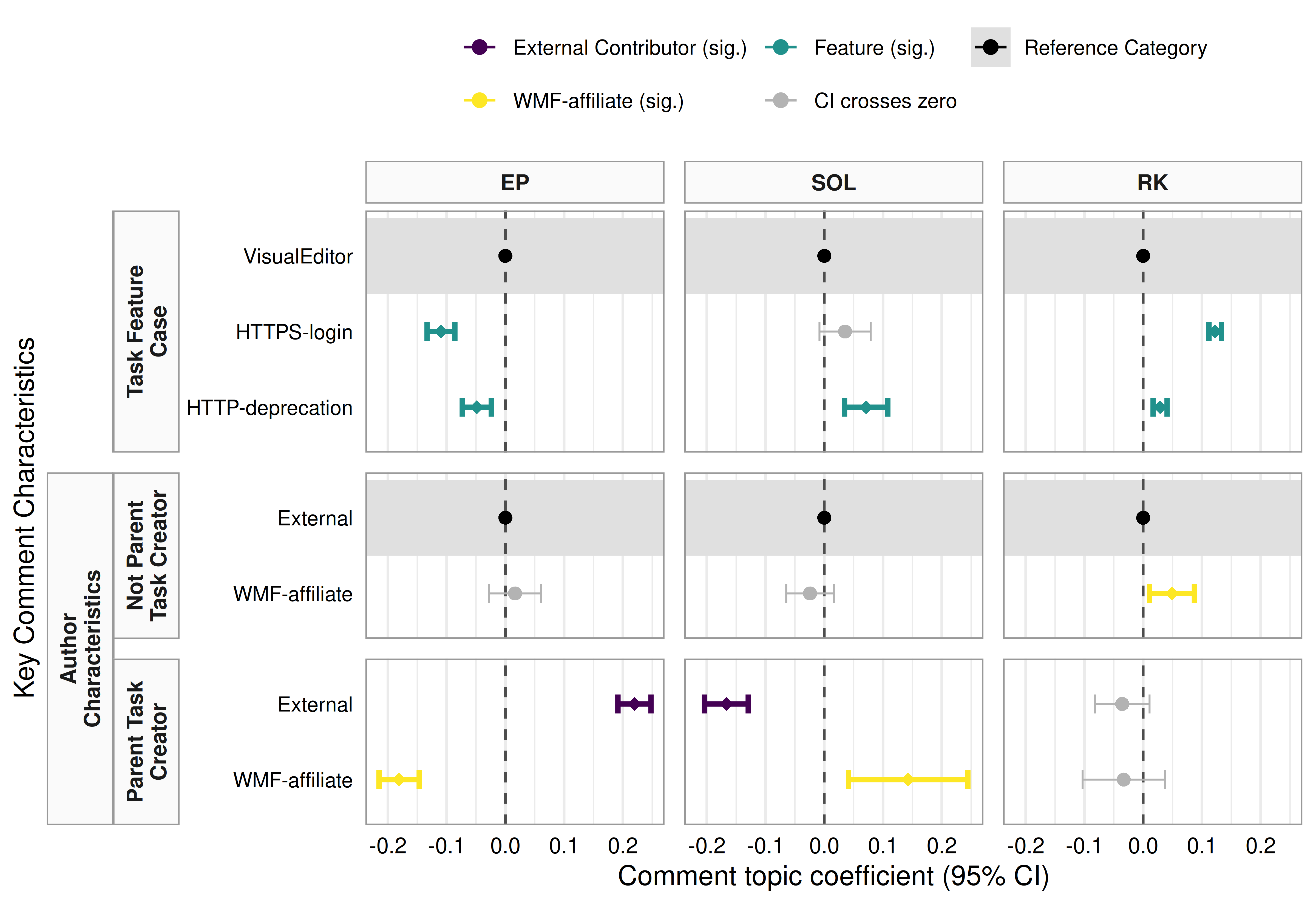}
        \caption{Plotted coefficient confidence intervals for the proportion of sentences in a comment that focus on one of the three semantic categories of Existing Problems (EP), Solutions (SOL) or Record Keeping (RK). These coefficients were estimated with the comment-level DSL model. The reference author persona (top row) is a comment author who is neither the Task author nor WMF-affiliated. The plots show that the intersection of affiliation and replying to one's own Task matters for comment focus. Full model results can be found in Appendix \ref{appendix:comment-dsl-table}.}
        \Description{Plotted coefficient confidence intervals for the proportion of sentences in a comment that focus on one of the three semantic categories of Existing Problems (EP), Solutions (SOL) or Record Keeping (RK). These coefficients were estimated with the comment-level DSL model. The reference author persona (top row) is a comment author who is neither the Task author nor WMF-affiliated. The plot indicates that when the comment author is a WMF-affiliate, they focus more on solutions-oriented discussions when replying to their own Task, while external contributors in the same situation focus more on describing the Task problem. When replying to a Task that someone else has created, the only significant difference is that WMF-affiliates will author more record-keeping updates than their external counterparts.}
        \label{fig:request_focus}
    \end{figure}

\subsection{RQ3: What are the differences in how steward affiliates and external contributors communicate within feature issue discussions?}
\label{subsection:comm-differences}

Our DSL models identified both contributor affiliation and feature deployment as important factors on the semantic topics of contributors' Task comments. Following manual investigation, Phabricator comments' conversational topics aligned with the WMF's steward responsibilities and use of off-platform meetings.

Our comment-level DSL models (Section \ref{subsection: dsl}) identified that the semantic focus of Phabricator comments varied alongside feature case, contributor affiliation, and whether or not a comment author was replying to their own Task. As shown in Figure \ref{fig:request_focus}, comments in \textit{VisualEditor} conversations focused more on identifying and describing problems than those in the \textit{HTTPS-login} (between 8.6\% and 13.3\% less EP discussion) and \textit{HTTP-deprecation} (between 2.4\% and 7.3\% less) cases. Comments in the protocol features instead discussed technical solutions. Our modeling also indicates that the effect of WMF-affiliation is contingent on whether or not the comment author is replying to their own Phabricator Task. When WMF contributors followed up on a Task that they created, their comments contained between 34\% and 46\% less discussion of existing problems and between 17\% and 44\% more discussion of problem solutions in comparison to external contributors in the same situation. Additionally, if the WMF-affiliate was commenting on a Task they did not create, they were more likely to be providing updates for work on the issue. These results align with the WMF's defined responsibilities to patch reported bugs and complete MediaWiki maintenance. Full model results are presented in Appendix \ref{appendix:comment-dsl-table}. These findings indicate that comments' semantic differences may be contingent on the characteristics of the comment's focal feature and conversation participants' roles in project development. 

\begin{figure}[t!]
    \centering
        \includegraphics[width=\linewidth]{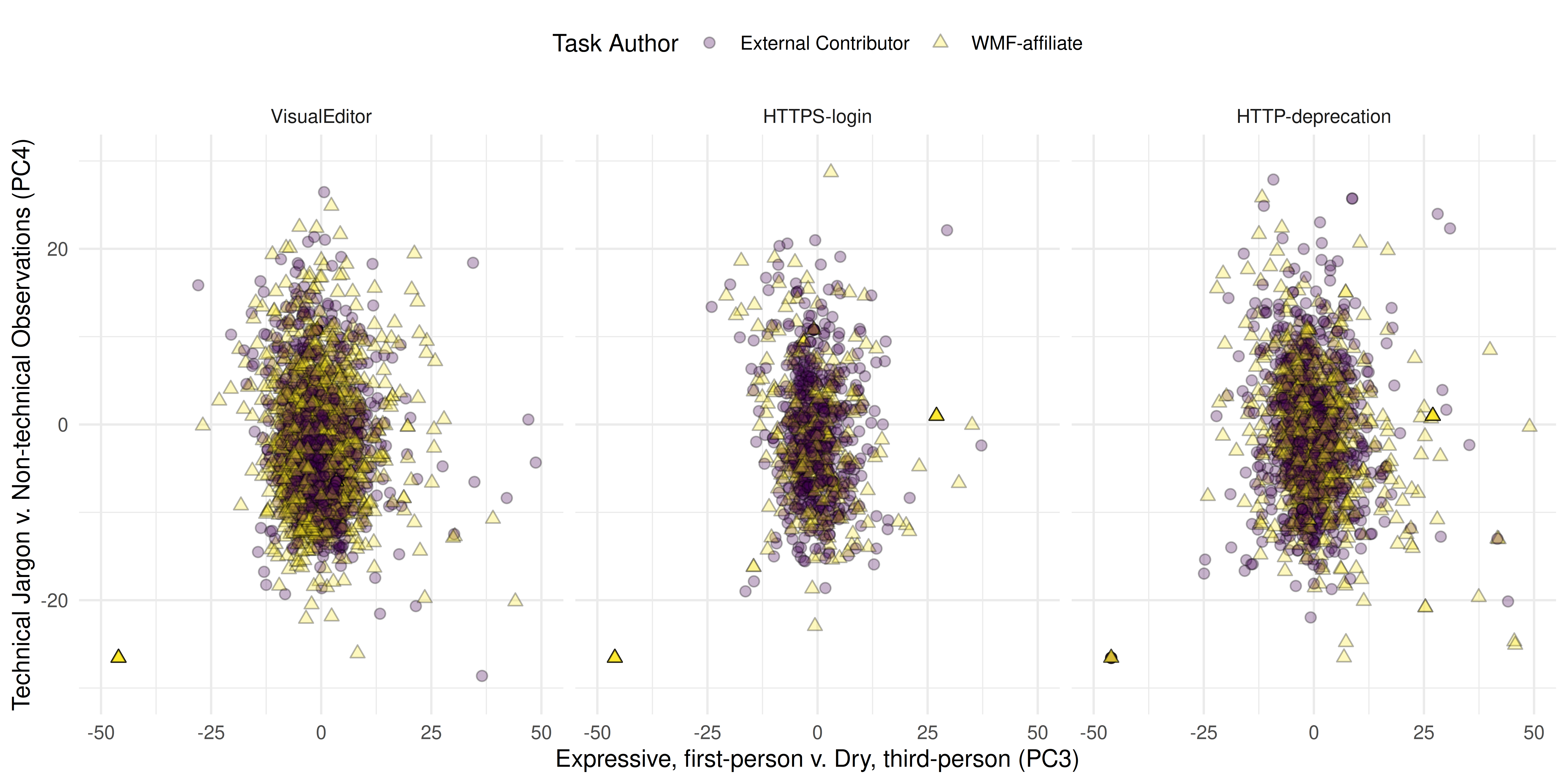}
        \caption{Affiliation-attributed $request$ Phabricator comments faceted by case and plotted along PC3 and PC4 of a PCA on \texttt{BiberPlus} features. All comments are clustered similarly, revealing no difference between authors' organizational affiliation and linguistic style for any case. Although similar clustering is found when comparing PC1 and PC2, we report PC3 and PC4 given the PCs' descriptive difference.} 
        \label{fig:request_pc}
        \Description{PCA clusters of $request$ Phabricator comments faceted by case and plotted along PC3 and PC4 of a PCA on \texttt{BiberPlus} features. Each dot is colored by the comment author's organizational affiliation. All comments are clustered similarly, revealing no difference between authors' organizational affiliation and linguistic style for any case.}
    \end{figure}

Semantic differences are further exemplified in comments where WMF affiliates recount off-platform meetings and decision-making. Examples of this include ``\textit{we decided in the meeting to remove [this Task] from the Q3 blockers list},'' ``\textit{Short term solution as decided by [WMF employee], [Wikia employee] and [WMF employee]: Make links not auto-extend in the model,}'' and ``\textit{This was discussed at the weekly meeting on 2015-06-30. We decided that it wasn't a priority for this quarter.}'' These comments indicate that for WMF affiliates with access to offline meetings, public comments the issue discussion were often updates for posterity rather than deliberative communication.

With the WMF's elevated developer responsibilities, WMF affiliates enjoy some privileged social status among MediaWiki contributors. Given prior work's establishment of linguistic style as an indicator of such social hierarchy \cite{biber_register_2009, han_characterizing_2024}, we might expect to see differences in communicative style between WMF affiliates and external contributors.
As shown in Figure \ref{fig:request_pc}, we see no such differences. Across our four-dimensional principal component space (PC1, PC2, PC3, PC4,) the Euclidean distance between the WMF-affiliate and external contributor group \texttt{requests} medoids is 0.47 while the mean absolute deviation across the PCs is 6.24; this separation-to-spread ratio of 0.08 indicates little difference between contributor population clusters. Furthermore, a one-way MANOVA revealed there was no significant effect of affiliation on the four-dimensional PCA space ($Pillai=0.000$; $p=0.28$). Without stylistic difference between WMF and external contributors, our results suggest that social hierarchy plays a limited role in the linguistic patterns of contributor discussions.

\section{Discussion}

Our results highlight the role of downstream single-implementation steward activity in upstream FLOSS development. From our case study comparisons, we are able to generate five conceptual propositions regarding specific details of a community-oriented single-implementation stewards' indirect influence over contributor collaboration \cite{eisenhardt_what_2021}. In this section, we present the propositions for future research and discuss implications for stewarded FLOSS development. 


\subsection{Steward Influence and Consolidation in Single-Implementation Projects}

Our first proposition is that (\textbf{P1}) \textit{in single-vendor stewardship, the timing and feature characteristics of downstream steward deployments indirectly shape how and when external contributors engage in upstream development}. In the \textit{VisualEditor} and \textit{HTTPS-login} deployments, we found that the count of new Phabricator Tasks created by external contributors spiked in the weeks following a feature's announcement or deployment on Wikipedia. This finding supports Riehle's claims that single-vendor stewards can leverage downstream user bases to identify problems and propose fixes in upstream FLOSS libraries \cite{riehle_single-vendor_2020}. Although this is the first study to identify evidence of this relationship between downstream implementations and upstream contribution, this finding is not necessarily surprising. Prior work has found that new contributions to FLOSS projects are often driven by contributors' own motivations as users of the project \cite{gerosa_shifting_2021, fang_this_2022} and that changes to UX can provoke collective user action \cite{devito_algorithms_2017, sedley_minimizing_2013}. With control of the FLOSS library's primary downstream implementation, single-implementation stewards can change the UX for the majority of library end-users, potentially motivating a large population of prospective contributors. This influence of users' attention shapes what motivations prospective contributors may have for engaging upstream. Future research is necessary to identify potential boundaries on this influence and provide greater detail into the role that attention plays in coordinating external contributors. 

We also propose that (\textbf{P2}) \textit{the scale of indirect steward influence on external contributors is contingent on the change's visibility to large, empowered end-user populations}. In \textit{VisualEditor}, external contributors created more post-deployment Tasks and developer conversations focused more on broken functionality than in the other two features. Our case study comparisons offer potential explanations for this between-case difference. One potential explanation lies in the WMF's reliance on English as its working language. \textit{VisualEditor} impacted a larger English-speaking user population (the feature was first deployed to English-language Wikipedia) than \textit{HTTPS-login} and \textit{HTTP-deprecation} (which most impacted Farsi and Chinese language communities). Further, \textit{VisualEditor} upset many English-languge Wikipedia editors \cite{osman_wikipedia_2015}, a large, engaged population of Wikimedia contributors. 
Furthermore, the visible nature of \textit{VisualEditor}'s GUI contrasts with the largely invisible, infrastructural nature of the \textit{HTTPS-login} and \textit{HTTP-deprecation} changes; prior work in infrastructure studies has highlighted user visibility as a critical factor the attention (or lack thereof) paid to specific technologies \cite{lievrouw_how_2002}. While we contend that these data suggests that the \textit{VisualEditor}'s public presentation to a large, empowered user population was a key factor in that case study's influx of external contributions to MediaWiki, more empirical research is necessary to identify which feature deployment details matter and which do not. 


Although the single-implementation model affords stewards indirect forms of influence, we also found evidence of the WMF's direct consolidation of Wikimedia development. As such, we propose that (\textbf{P3}) \textit{in single-implementation stewardship, the stewarding organization's direct consolidation of upstream development activity will increase with how relevant project functionality is to its own downstream implementation}. When comparing repository commits across feature deployments, we find that the WMF consolidates technical contributions towards Wikimedia features more than other types of MediaWiki work. This finding provides greater detail to prior research into steward consolidation of FLOSS development work \cite{orucevic-alagic_network_2014, zhou_inflow_2016, osborne_characterising_2025}, which had previously only examined general rates of contributions without consideration for specific areas of project functionality. Rather than suggesting that stewards always author the majority of project commits or strictly manage all technical decisions, our results suggest that single-implementation stewards primarily consolidate development work surrounding code that is relevant for their own downstream implementation while lightly engaging in other domains of library functionality. 

\subsection{Functional Explanations of Steward Hierarchy}

We propose that (\textbf{P4}) \textit{in community-oriented stewardship, steward affiliates can assume privileged development roles without creating a strong social hierarchy}. This proposition is supported by the lack of within-priority preference in Task resolution and the register similarity of WMF-affiliates and external contributors' developer conversations.
From prior work, we would expect the WMF's consolidation of feature-relevant technical work and use of offline meetings to lead to a social hierarchy within project development \cite{crowston_freelibre_2012, joblin_classifying_2017, osborne_characterising_2025} which might present in prioritizing WMF work or different linguistic registers between developer populations \cite{han_characterizing_2024, han_cross-status_2023}.
Although WMF contributors' Tasks were resolved faster than external contributors' in \textit{VisualEditor}, our findings indicate that this may have been mediated by the WMF's higher rates of high-priority triage labels. While the application of the triage labels is itself an opportunity for WMF prioritization, WMF Tasks were not triaged to higher priority levels in the two protocol cases. Similarly, our PCA comparisons of linguistic style markers as measured by Biber-style features found no differences between WMF affiliates and external contributors (Section \ref{subsection:comm-differences}). This contests Han et al.'s finding that socially elite developers use different linguistic styles than non-elite developers, though the authors note that social status effects are limited in projects with organizational stewards \cite{han_characterizing_2024}. While future empirical research is needed to identify which specific processes flatten potential social hierarchy, we believe that our findings may be attributable to the WMF's longstanding community relationships, commitment to stakeholder communication, and relatively transparent to employee activity.


As we identified differences in the subject matter of developer communication, we instead suggest that (\textbf{P5}) \textit{in community-oriented stewardship settings, differences in contributors' linguistic patterns can be attributed to the project's division of work}. This proposition directly addresses the open questions posed by Han et al. \cite{han_characterizing_2024} which ask whether linguistic patterns are more attributable to social status or functional developer roles. As shown in Section \ref{subsection:comm-differences}, differences in comment semantics are not only contingent on contributor affiliation with the WMF, but are also contingent on whether or not the comment author created the parent Task. External contributors replying to their own Task often focused on further explanation of broken functionality; WMF affiliates in the same conversational role instead discussed technical solutions to the underlying problem. As WMF affiliates are responsible for the implementation of bug fixes in MediaWiki governance, their focus on solutions-oriented discussions align with their specified functional roles within the project. Without any evidence of status-based hierarchy in developer conversations, this indicates that linguistic difference is attributable to developers' different specified responsibilities. As prior work in organizational theory suggests that status-based linguistic differences may be more apparent within decision making settings such as the WMF's offline developer meetings \cite{freeland_problems_2018, turco_conversational_2016}, more empirical research is necessary to validate this proposition. 

\section{Limitations and Threats to Validity}
\label{sec:limitations}

With all three of our feature deployment cases occurring within the Wikimedia-MediaWiki project, our findings are limited by our empirical setting. This limitation is inherent to case study analysis. Theoretically-motivated selection of a few cases is well-suited to extend existing theoretical concepts \cite{eisenhardt_what_2021}; as such, our main contributions are conceptual propositions rather than generalizeable empirical findings. Our setting of the Wikimedia ecosystem has a substantial history as a setting for academic research of governance and collaboration within online peer-production \cite{hwang_rules_2022, keegan_hot_2011}. However, it is likely that differences in organizational characteristics such as community-steward relationship and steward structure may impact our findings; the WMF's relationship to external MediaWiki contributors may be unique or atypical. As stated in Section \ref{subsection:rq1}, further research can investigate this directly. 

Moreover, the limited time frame of our three cases risks constraining our findings to a specific era of MediaWiki development. All three cases take place between Fall 2012 and Fall 2015. We decided to sample within this temporal similarity to limit unobserved changes to the WMF or MediaWiki environments between case studies. However, this decision risks dating the findings. However, given that some of our findings aligns with key findings of recent studies into single-vendor stewardship \cite{osborne_characterising_2025, zhou_how_2020, riehle_single-vendor_2020}, the role of steward organizations in FLOSS project development may not have changed much. Again, future research can assess this. 

The complexity of MediaWiki development also leads to potential sampling issues in our study. Though Wikimedia's engineering planning and development activity data is more widely available than most other formal organizations, we struggled to identify which issues were relevant to our feature deployment cases. With the complexity of cross-library feature dependencies in such a large project, we believed that a key-term approach would include the most relevant issues. With researcher-defined key terms, we risk including adjacent but irrelevant issue data or missing alternative, community-defined terms entirely. Moreover, we have identified examples of off-platform, feature-relevant discussions (Section \ref{subsection:comm-differences}); we are unable to collect internal WMF meeting transcripts. Though these factors remain a risk the validity of our comment data, we believe our conservative key-term selection (see Section \ref{subsubsection: phabricator-data}) bounds our data appropriately.

The temporal overlap of the three cases we analyze may create additional measurement issues and hidden dependencies between observations in our data. Such overlap is a common trait of feature deployments within large systems. Also, we have taken several steps to maintain the validity of our DSL regression model. \textit{VisualEditor} (07-01-2013) and \textit{HTTPS-login} (08-28-2013) are deployed as default functionality only two months apart. We are confident that the underlying feature deployments are distinct: a GUI editor and new authentication protocol are semantically different within project functionality. As \textit{HTTPS-login} and \textit{HTTP-deprecation} are functionally similar, we treated the \textit{HTTPS-login} deployment as the opt-in testing for the \textit{HTTP-deprecation}. To avoid duplicate issues in our ITS data, the first thirteen weeks of the \textit{HTTP-deprecation} process were removed: all relevant issues created during that time span are present in the last 13 weeks of the \textit{HTTPS-login} case. Given the multiplicity of work occurring at any one time for a software project of this scale, the timelines of major feature deployments may often overlap or conflict. \footnote{For example, Signal irregularly publishes releases on the distributed FLOSS project \texttt{libsignal}, with major changes often released within days of each other. See \href{https://github.com/signalapp/libsignal/releases?page=2}{\texttt{signalapp/libsignal} Releases, Page 2 }} We believe that our mitigation steps are a useful approach for addressing this common issue, but cannot rule out the threat entirely. 



\section{Conclusion}

Through a quantitative case analysis of three contentious single-implementation feature deployments, we illustrate the role of indirect steward influence in FLOSS development. 
First, we highlight the role of of downstream deployments in when and where external contributors support upstream development. Depending on feature characteristics, external contributors authored waves of new MediaWiki Tasks in the weeks following feature deployments on Wikimedia. Second, we find that single-implementation stewards do not consolidate development work for all types of project functionality. Rather, steward affiliates may author the majority of technical work for functionality that is relevant to the their own downstream use. Despite these examples of single-implementation centralization, we find little evidence of social hierarchy in contributor collaboration. Instead, patterns of collaboration and communication seemed to follow defined contributor roles and responsibilities. These findings suggest that the single-implementation model affords stewards indirect influence over developer coordination through the dependency relationship. In community-oriented stewardship, indirect influence may support less hierarchical social relationships between the steward organization and volunteer contributors.  We synthesize these findings into five conceptual propositions for future research. Given the infrastructural role that many single-implementation FLOSS projects play in global software supply chains, more scholarly and practical work is necessary to support maintainers and contributors in these critical FLOSS projects. 

\begin{acks}
We thank the members of the MediaWiki and Wikimedia communities who have made their records and data available to the public. We also thank Rob Voigt for his assistance and feedback in language modeling; Nate TeBlunthuis for his discussions surrounding bias-corrected modeling; Eric Fassbender, Jonghyun Jee, Tais Martinez, Kaitlyn Yoon, and Thy Nguyen for their assistance labeling Task comments; members of the Community Data Science Collective and the CollabLab for their feedback on this paper; and attendees of WikiWorkshop 2025 and FOSSY 2025 \& 2026 for their feedback on earlier versions of this study. We gratefully acknowledge the support of a grant through the fourth cohort of the Digital Infrastructure Insights Fund (D//F), fiscally supported by Aspiration. This work was conducted using the Hyak supercomputer at the University of Washington as well as research computing resources at Northwestern University.
\end{acks}

\bibliographystyle{ACM-Reference-Format}
\bibliography{mw_cscw_manuscript.bib}

@article{germonprez_eight_2018,
	title = {Eight {Observations} and 24 {Research} {Questions} {About} {Open} {Source} {Projects}: {Illuminating} {New} {Realities}},
	volume = {2},
	shorttitle = {Eight {Observations} and 24 {Research} {Questions} {About} {Open} {Source} {Projects}},
	url = {https://dl.acm.org/doi/10.1145/3274326},
	doi = {10.1145/3274326},
	number = {CSCW},
	urldate = {2023-12-03},
	journal = {Proceedings of the ACM on Human-Computer Interaction},
	author = {Germonprez, Matt and Link, Georg J.P. and Lumbard, Kevin and Goggins, Sean},
	month = nov,
	year = {2018},
	pages = {57:1--57:22},
}

@book{turco_conversational_2016,
	title = {The {Conversational} {Firm}: {Rethinking} {Bureaucracy} in the {Age} of {Social} {Media}},
	isbn = {978-0-231-54195-4},
	shorttitle = {The {Conversational} {Firm}},
	publisher = {Columbia University Press},
	author = {Turco, Catherine J.},
	month = sep,
	year = {2016},
}

@article{freeland_problems_2018,
	title = {The {Problems} and {Promise} of {Hierarchy}: {Voice} {Rights} and the {Firm}},
	volume = {5},
	issn = {23306696},
	shorttitle = {The {Problems} and {Promise} of {Hierarchy}},
	url = {https://www.sociologicalscience.com/articles-v5-7-143/},
	doi = {10.15195/v5.a7},
	language = {en},
	urldate = {2024-05-20},
	journal = {Sociological Science},
	author = {Freeland, Robert and Zuckerman Sivan, Ezra},
	year = {2018},
	pages = {143--181},
}

@phdthesis{osman_wikipedia_2015,
	type = {Doctoral {Thesis}},
	title = {{WIKIPEDIA}: {ACCESS} {AND} {PARTICIPATION} {IN} {AN} {OPEN} {ENCYCLOPAEDIA}},
	language = {en},
	school = {Queensland University of Technology},
	author = {Osman, Kim},
	year = {2015},
}

@article{eisenhardt_what_2021,
	title = {What is the {Eisenhardt} {Method}, really?},
	volume = {19},
	issn = {1476-1270},
	url = {https://doi.org/10.1177/1476127020982866},
	doi = {10.1177/1476127020982866},
	language = {en},
	number = {1},
	urldate = {2024-12-14},
	journal = {Strategic Organization},
	publisher = {SAGE Publications},
	author = {Eisenhardt, Kathleen M},
	month = feb,
	year = {2021},
	pages = {147--160},
}

@inproceedings{joblin_classifying_2017,
	address = {Buenos Aires, Argentina},
	series = {{ICSE} '17},
	title = {Classifying developers into core and peripheral: an empirical study on count and network metrics},
	isbn = {978-1-5386-3868-2},
	shorttitle = {Classifying developers into core and peripheral},
	url = {https://dl.acm.org/doi/10.1109/ICSE.2017.23},
	doi = {10.1109/ICSE.2017.23},
	urldate = {2025-03-17},
	booktitle = {Proceedings of the 39th {International} {Conference} on {Software} {Engineering}},
	publisher = {IEEE Press},
	author = {Joblin, Mitchell and Apel, Sven and Hunsen, Claus and Mauerer, Wolfgang},
	month = may,
	year = {2017},
	pages = {164--174},
}

@article{zhang_companies_2021,
	title = {Companies’ {Participation} in {OSS} {Development}–{An} {Empirical} {Study} of {OpenStack}},
	volume = {47},
	issn = {1939-3520},
	url = {https://ieeexplore.ieee.org/document/8862903/},
	doi = {10.1109/TSE.2019.2946156},
	number = {10},
	urldate = {2025-05-22},
	journal = {IEEE Transactions on Software Engineering},
	author = {Zhang, Yuxia and Zhou, Minghui and Mockus, Audris and Jin, Zhi},
	month = oct,
	year = {2021},
	pages = {2242--2259},
}

@article{zhou_inflow_2016,
	title = {Inflow and {Retention} in {OSS} {Communities} with {Commercial} {Involvement}: {A} {Case} {Study} of {Three} {Hybrid} {Projects}},
	volume = {25},
	issn = {1049-331X},
	shorttitle = {Inflow and {Retention} in {OSS} {Communities} with {Commercial} {Involvement}},
	url = {https://dl.acm.org/doi/10.1145/2876443},
	doi = {10.1145/2876443},
	number = {2},
	urldate = {2025-05-22},
	journal = {ACM Trans. Softw. Eng. Methodol.},
	author = {Zhou, Minghui and Mockus, Audris and Ma, Xiujuan and Zhang, Lu and Mei, Hong},
	month = apr,
	year = {2016},
	pages = {13:1--13:29},
}

@article{bogart_when_2021,
	title = {When and {How} to {Make} {Breaking} {Changes}: {Policies} and {Practices} in 18 {Open} {Source} {Software} {Ecosystems}},
	volume = {30},
	issn = {1049-331X},
	shorttitle = {When and {How} to {Make} {Breaking} {Changes}},
	url = {https://dl.acm.org/doi/10.1145/3447245},
	doi = {10.1145/3447245},
	number = {4},
	urldate = {2025-05-23},
	journal = {ACM Trans. Softw. Eng. Methodol.},
	author = {Bogart, Chris and Kästner, Christian and Herbsleb, James and Thung, Ferdian},
	month = jul,
	year = {2021},
	pages = {42:1--42:56},
}

@article{barcomb_uncovering_2020,
	title = {Uncovering the {Periphery}: {A} {Qualitative} {Survey} of {Episodic} {Volunteering} in {Free}/{Libre} and {Open} {Source} {Software} {Communities}},
	volume = {46},
	issn = {1939-3520},
	shorttitle = {Uncovering the {Periphery}},
	url = {https://ieeexplore.ieee.org/document/8477174/},
	doi = {10.1109/TSE.2018.2872713},
	number = {9},
	urldate = {2025-05-25},
	journal = {IEEE Transactions on Software Engineering},
	publisher = {IEEE Press},
	author = {Barcomb, Ann and Kaufmann, Andreas and Riehle, Dirk and Stol, Klaas-Jan and Fitzgerald, Brian},
	month = sep,
	year = {2020},
	pages = {962--980},
}

@article{osborne_characterising_2025,
	title = {Characterising {Open} {Source} {Co}-opetition in {Company}-hosted {Open} {Source} {Software} {Projects}: {The} {Cases} of {PyTorch}, {TensorFlow}, and {Transformers}},
	volume = {9},
	issn = {2573-0142},
	shorttitle = {Characterising {Open} {Source} {Co}-opetition in {Company}-hosted {Open} {Source} {Software} {Projects}},
	url = {https://dl.acm.org/doi/10.1145/3710944},
	doi = {10.1145/3710944},
	language = {en},
	number = {2},
	urldate = {2025-05-26},
	journal = {Proceedings of the ACM on Human-Computer Interaction},
	author = {Osborne, Cailean and Daneshyan, Farbod and He, Runzhi and Ye, Hengzhi and Zhang, Yuxia and Zhou, Minghui},
	month = may,
	year = {2025},
	pages = {1--30},
}

@inproceedings{teixeira_collaboration_2014,
	address = {New York, NY, USA},
	series = {{SIGSIM}-{CPR} '14},
	title = {Collaboration in the open-source arena: the webkit case},
	isbn = {978-1-4503-2625-4},
	shorttitle = {Collaboration in the open-source arena},
	url = {https://doi.org/10.1145/2599990.2600009},
	doi = {10.1145/2599990.2600009},
	urldate = {2025-05-26},
	booktitle = {Proceedings of the 52nd {ACM} conference on {Computers} and people research},
	publisher = {Association for Computing Machinery},
	author = {Teixeira, Jose and Lin, Tingting},
	month = may,
	year = {2014},
	pages = {121--129},
}

@article{west_role_2008,
	title = {The {Role} of {Participation} {Architecture} in {Growing} {Sponsored} {Open} {Source} {Communities}},
	volume = {15},
	issn = {1366-2716},
	url = {https://doi.org/10.1080/13662710801970142},
	doi = {10.1080/13662710801970142},
	number = {2},
	urldate = {2025-06-05},
	journal = {Industry and Innovation},
	publisher = {Routledge},
	author = {West, Joel and and O'mahony, Siobhán},
	month = apr,
	year = {2008},
	note = {\_eprint: https://doi.org/10.1080/13662710801970142},
	pages = {145--168},
}

@article{egami_using_2023,
	title = {Using {Imperfect} {Surrogates} for {Downstream} {Inference}: {Design}-based {Supervised} {Learning} for {Social} {Science} {Applications} of {Large} {Language} {Models}},
	volume = {36},
	shorttitle = {Using {Imperfect} {Surrogates} for {Downstream} {Inference}},
	url = {https://proceedings.neurips.cc/paper_files/paper/2023/hash/d862f7f5445255090de13b825b880d59-Abstract-Conference.html},
	language = {en},
	urldate = {2025-06-09},
	journal = {Advances in Neural Information Processing Systems},
	author = {Egami, Naoki and Hinck, Musashi and Stewart, Brandon and Wei, Hanying},
	month = dec,
	year = {2023},
	pages = {68589--68601},
}

@article{qiu_signals_2019,
	title = {The {Signals} that {Potential} {Contributors} {Look} for {When} {Choosing} {Open}-source {Projects}},
	volume = {3},
	url = {https://dl.acm.org/doi/10.1145/3359224},
	doi = {10.1145/3359224},
	number = {CSCW},
	urldate = {2024-06-10},
	journal = {Proceedings of the ACM on Human-Computer Interaction},
	author = {Qiu, Huilian Sophie and Li, Yucen Lily and Padala, Susmita and Sarma, Anita and Vasilescu, Bogdan},
	month = nov,
	year = {2019},
	pages = {122:1--122:29},
}

@article{biber_complexity_1992,
	title = {On the complexity of discourse complexity: {A} multidimensional analysis},
	volume = {15},
	issn = {0163-853X},
	shorttitle = {On the complexity of discourse complexity},
	url = {https://doi.org/10.1080/01638539209544806},
	doi = {10.1080/01638539209544806},
	number = {2},
	urldate = {2025-07-21},
	journal = {Discourse Processes},
	publisher = {Routledge},
	author = {Biber, Douglas},
	month = apr,
	year = {1992},
	note = {\_eprint: https://doi.org/10.1080/01638539209544806},
	pages = {133--163},
}

@book{biber_register_2009,
	address = {Cambridge, United Kingdom},
	title = {Register, {Genre}, and {Style}},
	isbn = {978-0-511-81435-8},
	url = {https://www.cambridge.org/core/books/register-genre-and-style/55217DB70BD87C93FA2BBA70DB4C2575},
	publisher = {Cambridge University Press},
	author = {Biber, Douglas and Conrad, Susan},
	year = {2009},
}

@misc{alkiek_neurobiber_2025,
	title = {Neurobiber: {Fast} and {Interpretable} {Stylistic} {Feature} {Extraction}},
	shorttitle = {Neurobiber},
	url = {http://arxiv.org/abs/2502.18590},
	doi = {10.48550/arXiv.2502.18590},
	language = {en},
	urldate = {2025-10-15},
	publisher = {arXiv},
	author = {Alkiek, Kenan and Wegmann, Anna and Zhu, Jian and Jurgens, David},
	month = feb,
	year = {2025},
	note = {arXiv:2502.18590 [cs]},
}

@article{zhang_chromium_2023,
	title = {Chromium as a tool of logistical power: {A} material political economy of open-source},
	volume = {10},
	issn = {2053-9517},
	shorttitle = {Chromium as a tool of logistical power},
	url = {https://doi.org/10.1177/20539517231182399},
	doi = {10.1177/20539517231182399},
	language = {EN},
	number = {1},
	urldate = {2025-12-12},
	journal = {Big Data \& Society},
	publisher = {SAGE Publications Ltd},
	author = {Zhang, Bolun and Carpano, Davide},
	month = jan,
	year = {2023},
	pages = {20539517231182399},
}

@inproceedings{tridgell_stewardship_2025,
	address = {New York, NY, USA},
	series = {{FAccT} '25},
	title = {‘{Stewardship}’ as a {Fair}, {Accountable} and {Transparent} {Model} for {Free} and {Open}-{Source} {Software} {Governance}? {Looking} {Beyond} the {EU}’s {Cyber} {Resilience} {Act}},
	isbn = {979-8-4007-1482-5},
	shorttitle = {‘{Stewardship}’ as a {Fair}, {Accountable} and {Transparent} {Model} for {Free} and {Open}-{Source} {Software} {Governance}?},
	url = {https://dl.acm.org/doi/10.1145/3715275.3732032},
	doi = {10.1145/3715275.3732032},
	urldate = {2025-12-14},
	booktitle = {Proceedings of the 2025 {ACM} {Conference} on {Fairness}, {Accountability}, and {Transparency}},
	publisher = {Association for Computing Machinery},
	author = {Tridgell, Jennifer and Singh, Jatinder},
	month = jun,
	year = {2025},
	pages = {473--484},
}

@article{stewart_impact_2006,
	title = {The {Impact} of {Ideology} on {Effectiveness} in {Open} {Source} {Software} {Development} {Teams1},2},
	volume = {30},
	issn = {0276-7783},
	url = {https://dx.doi.org/10.2307/25148732},
	doi = {10.2307/25148732},
	language = {en},
	number = {2},
	urldate = {2025-12-15},
	journal = {Management Information Systems Quarterly},
	publisher = {MIS Quarterly},
	author = {Stewart, Katherine J. and Gosain, Sanjay},
	month = jun,
	year = {2006},
	pages = {291--314},
}

@article{crowston_freelibre_2012,
	title = {Free/{Libre} open-source software development: {What} we know and what we do not know},
	volume = {44},
	issn = {0360-0300, 1557-7341},
	shorttitle = {Free/{Libre} open-source software development},
	url = {https://dl.acm.org/doi/10.1145/2089125.2089127},
	doi = {10.1145/2089125.2089127},
	language = {en},
	number = {2},
	urldate = {2025-12-15},
	journal = {ACM Computing Surveys},
	author = {Crowston, Kevin and Wei, Kangning and Howison, James and Wiggins, Andrea},
	month = feb,
	year = {2012},
	pages = {1--35},
}

@article{li_opportunities_2022,
	title = {Opportunities and {Challenges} in {Repeated} {Revisions} to {Pull}-{Requests}: {An} {Empirical} {Study}},
	volume = {6},
	shorttitle = {Opportunities and {Challenges} in {Repeated} {Revisions} to {Pull}-{Requests}},
	url = {https://dl.acm.org/doi/10.1145/3555208},
	doi = {10.1145/3555208},
	number = {CSCW2},
	urldate = {2025-12-15},
	journal = {Proc. ACM Hum.-Comput. Interact.},
	author = {Li, Zhixing and Yu, Yue and Wang, Tao and Li, Shanshan and Wang, Huaimin},
	month = nov,
	year = {2022},
	pages = {317:1--317:35},
}

@article{klug_they_2021,
	title = {"{They} {Can} {Only} {Ever} {Guide}": {How} an {Open} {Source} {Software} {Community} {Uses} {Roadmaps} to {Coordinate} {Effort}},
	volume = {5},
	shorttitle = {"{They} {Can} {Only} {Ever} {Guide}"},
	url = {https://dl.acm.org/doi/10.1145/3449232},
	doi = {10.1145/3449232},
	number = {CSCW1},
	urldate = {2025-03-26},
	journal = {Proc. ACM Hum.-Comput. Interact.},
	author = {Klug, Daniel and Bogart, Christopher and Herbsleb, James D.},
	month = apr,
	year = {2021},
	pages = {158:1--158:28},
}

@article{li_systematic_2025,
	title = {Systematic {Literature} {Review} of {Commercial} {Participation} in {Open} {Source} {Software}},
	volume = {34},
	issn = {1049-331X},
	url = {https://doi.org/10.1145/3690632},
	doi = {10.1145/3690632},
	number = {2},
	urldate = {2025-12-15},
	journal = {ACM Trans. Softw. Eng. Methodol.},
	author = {Li, Xuetao and Zhang, Yuxia and Osborne, Cailean and Zhou, Minghui and Jin, Zhi and Liu, Hui},
	month = jan,
	year = {2025},
	pages = {33:1--33:31},
}

@inproceedings{bertram_communication_2010,
	address = {New York, NY, USA},
	series = {{CSCW} '10},
	title = {Communication, collaboration, and bugs: the social nature of issue tracking in small, collocated teams},
	isbn = {978-1-60558-795-0},
	shorttitle = {Communication, collaboration, and bugs},
	url = {https://dl.acm.org/doi/10.1145/1718918.1718972},
	doi = {10.1145/1718918.1718972},
	urldate = {2025-12-15},
	booktitle = {Proceedings of the 2010 {ACM} conference on {Computer} supported cooperative work},
	publisher = {Association for Computing Machinery},
	author = {Bertram, Dane and Voida, Amy and Greenberg, Saul and Walker, Robert},
	month = feb,
	year = {2010},
	pages = {291--300},
}

@inproceedings{gousios_work_2016,
	address = {New York, NY, USA},
	series = {{ICSE} '16},
	title = {Work practices and challenges in pull-based development: the contributor's perspective},
	isbn = {978-1-4503-3900-1},
	shorttitle = {Work practices and challenges in pull-based development},
	url = {https://dl.acm.org/doi/10.1145/2884781.2884826},
	doi = {10.1145/2884781.2884826},
	urldate = {2025-12-15},
	booktitle = {Proceedings of the 38th {International} {Conference} on {Software} {Engineering}},
	publisher = {Association for Computing Machinery},
	author = {Gousios, Georgios and Storey, Margaret-Anne and Bacchelli, Alberto},
	month = may,
	year = {2016},
	pages = {285--296},
}

@article{han_characterizing_2024,
	title = {Characterizing {Developers}' {Linguistic} {Behaviors} in {Open} {Source} {Development} across {Their} {Social} {Statuses}},
	volume = {8},
	issn = {2573-0142},
	url = {https://dl.acm.org/doi/10.1145/3637306},
	doi = {10.1145/3637306},
	language = {en},
	number = {CSCW1},
	urldate = {2025-12-15},
	journal = {Proceedings of the ACM on Human-Computer Interaction},
	author = {Han, Yisi and Wang, Zhendong and Feng, Yang and Zhao, Zhihong and Wang, Yi},
	month = apr,
	year = {2024},
	pages = {1--33},
}

@inproceedings{fang_this_2022,
	address = {New York, NY, USA},
	series = {{ICSE} '22},
	title = {"{This} is damn slick!": estimating the impact of tweets on open source project popularity and new contributors},
	isbn = {978-1-4503-9221-1},
	shorttitle = {"{This} is damn slick!"},
	url = {https://dl.acm.org/doi/10.1145/3510003.3510121},
	doi = {10.1145/3510003.3510121},
	urldate = {2025-12-15},
	booktitle = {Proceedings of the 44th {International} {Conference} on {Software} {Engineering}},
	publisher = {Association for Computing Machinery},
	author = {Fang, Hongbo and Lamba, Hemank and Herbsleb, James and Vasilescu, Bogdan},
	month = jul,
	year = {2022},
	pages = {2116--2129},
}

@article{riehle_single-vendor_2020,
	title = {Single-{Vendor} {Open} {Source} {Firms}},
	volume = {53},
	issn = {1558-0814},
	url = {https://ieeexplore.ieee.org/document/9062364/},
	doi = {10.1109/MC.2020.2969672},
	number = {4},
	urldate = {2026-01-08},
	journal = {Computer},
	publisher = {IEEE Computer Society},
	author = {Riehle, Dirk},
	month = apr,
	year = {2020},
	pages = {68--72},
}

@article{wurzel_goncalves_interpersonal_2022,
	title = {Interpersonal {Conflicts} {During} {Code} {Review}: {Developers}' {Experience} and {Practices}},
	volume = {6},
	shorttitle = {Interpersonal {Conflicts} {During} {Code} {Review}},
	url = {https://dl.acm.org/doi/10.1145/3512945},
	doi = {10.1145/3512945},
	number = {CSCW1},
	urldate = {2026-01-09},
	journal = {Proc. ACM Hum.-Comput. Interact.},
	author = {Wurzel Gonçalves, Pavlína and Çalikli, Gül and Bacchelli, Alberto},
	month = apr,
	year = {2022},
	pages = {98:1--98:33},
}

@article{feng_addressing_2025,
	title = {Addressing {OSS} {Community} {Managers}’ {Challenges} in {Contributor} {Retention}},
	issn = {1049-331X},
	url = {https://dl.acm.org/doi/10.1145/3769012},
	doi = {10.1145/3769012},
	urldate = {2026-01-09},
	journal = {ACM Trans. Softw. Eng. Methodol.},
	author = {Feng, Zixuan and Kimura, Katie and Trinkenreich, Bianca and Steinmacher, Igor and Gerosa, Marco and Sarma, Anita},
	month = sep,
	year = {2025},
	note = {Just Accepted},
}

@inproceedings{destefanis_measuring_2018,
	address = {New York, NY, USA},
	series = {{SEmotion} '18},
	title = {On measuring affects of github issues' commenters},
	isbn = {978-1-4503-5751-7},
	url = {https://dl.acm.org/doi/10.1145/3194932.3194936},
	doi = {10.1145/3194932.3194936},
	urldate = {2026-01-09},
	booktitle = {Proceedings of the 3rd {International} {Workshop} on {Emotion} {Awareness} in {Software} {Engineering}},
	publisher = {Association for Computing Machinery},
	author = {Destefanis, Giuseppe and Ortu, Marco and Bowes, David and Marchesi, Michele and Tonelli, Roberto},
	month = jun,
	year = {2018},
	pages = {14--19},
}

@inproceedings{zhou_how_2020,
	address = {New York, NY, USA},
	series = {{ICSE} '20},
	title = {How has forking changed in the last 20 years? a study of hard forks on {GitHub}},
	isbn = {978-1-4503-7121-6},
	shorttitle = {How has forking changed in the last 20 years?},
	url = {https://dl.acm.org/doi/10.1145/3377811.3380412},
	doi = {10.1145/3377811.3380412},
	urldate = {2026-01-09},
	booktitle = {Proceedings of the {ACM}/{IEEE} 42nd {International} {Conference} on {Software} {Engineering}},
	publisher = {Association for Computing Machinery},
	author = {Zhou, Shurui and Vasilescu, Bogdan and Kästner, Christian},
	month = oct,
	year = {2020},
	pages = {445--456},
}

@misc{lane_future_2013,
	title = {The future of {HTTPS} on {Wikimedia} projects},
	url = {https://diff.wikimedia.org/2013/08/01/future-https-wikimedia-projects/},
	language = {en-US},
	urldate = {2026-01-10},
	journal = {Diff},
	author = {Lane, Ryan},
	month = aug,
	year = {2013},
}

@article{pedregosa_scikit-learn_2011,
	title = {Scikit-learn: {Machine} {Learning} in {Python}},
	volume = {12},
	issn = {1533-7928},
	shorttitle = {Scikit-learn},
	url = {http://jmlr.org/papers/v12/pedregosa11a.html},
	number = {85},
	urldate = {2026-01-10},
	journal = {Journal of Machine Learning Research},
	author = {Pedregosa, Fabian and Varoquaux, Gaël and Gramfort, Alexandre and Michel, Vincent and Thirion, Bertrand and Grisel, Olivier and Blondel, Mathieu and Prettenhofer, Peter and Weiss, Ron and Dubourg, Vincent and Vanderplas, Jake and Passos, Alexandre and Cournapeau, David and Brucher, Matthieu and Perrot, Matthieu and Duchesnay, Édouard},
	year = {2011},
	pages = {2825--2830},
}

@inproceedings{manning_stanford_2014,
	address = {Baltimore, Maryland},
	title = {The {Stanford} {CoreNLP} {Natural} {Language} {Processing} {Toolkit}},
	url = {http://aclweb.org/anthology/P14-5010},
	doi = {10.3115/v1/P14-5010},
	language = {en},
	urldate = {2026-01-11},
	booktitle = {Proceedings of 52nd {Annual} {Meeting} of the {Association} for {Computational} {Linguistics}: {System} {Demonstrations}},
	publisher = {Association for Computational Linguistics},
	author = {Manning, Christopher and Surdeanu, Mihai and Bauer, John and Finkel, Jenny and Bethard, Steven and McClosky, David},
	year = {2014},
	pages = {55--60},
}

@article{barcomb_managing_2022,
	title = {Managing {Episodic} {Volunteers} in {Free}/{Libre}/{Open} {Source} {Software} {Communities}},
	volume = {48},
	copyright = {https://ieeexplore.ieee.org/Xplorehelp/downloads/license-information/IEEE.html},
	issn = {0098-5589, 1939-3520, 2326-3881},
	url = {https://ieeexplore.ieee.org/document/9057411/},
	doi = {10.1109/TSE.2020.2985093},
	language = {en},
	number = {1},
	urldate = {2026-01-17},
	journal = {IEEE Transactions on Software Engineering},
	publisher = {IEEE Press},
	author = {Barcomb, Ann and Stol, Klaas-Jan and Fitzgerald, Brian and Riehle, Dirk},
	month = jan,
	year = {2022},
	pages = {260--277},
}

@misc{foundation_wikimedia_2019,
	title = {Wikimedia {Foundation} urges {Chinese} authorities to lift block of {Wikipedia} in {China}},
	url = {https://wikimediafoundation.org/news/2019/05/17/wikimedia-foundation-urges-chinese-authorities-to-lift-block-of-wikipedia-in-china/},
	language = {en-US},
	urldate = {2026-01-18},
	journal = {Wikimedia Foundation},
	author = {Foundation, Wikimedia},
	month = may,
	year = {2019},
}

@article{frey_effective_2023,
	title = {Effective voice: {Beyond} exit and affect in online communities},
	volume = {25},
	issn = {1461-4448},
	shorttitle = {Effective voice},
	url = {https://doi.org/10.1177/14614448211044025},
	doi = {10.1177/14614448211044025},
	language = {EN},
	number = {9},
	urldate = {2026-01-18},
	journal = {New Media \& Society},
	publisher = {SAGE Publications},
	author = {Frey, Seth and Schneider, Nathan},
	month = sep,
	year = {2023},
	pages = {2381--2398},
}

@article{hwang_rules_2022,
	title = {Rules and {Rule}-{Making} in the {Five} {Largest} {Wikipedias}},
	volume = {16},
	copyright = {Copyright (c) 2022 Association for the Advancement of Artificial Intelligence},
	issn = {2334-0770},
	url = {https://ojs.aaai.org/index.php/ICWSM/article/view/19297},
	doi = {10.1609/icwsm.v16i1.19297},
	language = {en},
	urldate = {2026-01-19},
	journal = {Proceedings of the International AAAI Conference on Web and Social Media},
	author = {Hwang, Sohyeon and Shaw, Aaron},
	month = may,
	year = {2022},
	pages = {347--357},
}

@inproceedings{keegan_hot_2011,
	address = {New York, NY, USA},
	series = {{WikiSym} '11},
	title = {Hot off the wiki: dynamics, practices, and structures in {Wikipedia}'s coverage of the {Tōhoku} catastrophes},
	isbn = {978-1-4503-0909-7},
	shorttitle = {Hot off the wiki},
	url = {https://dl.acm.org/doi/10.1145/2038558.2038577},
	doi = {10.1145/2038558.2038577},
	urldate = {2026-01-19},
	booktitle = {Proceedings of the 7th {International} {Symposium} on {Wikis} and {Open} {Collaboration}},
	publisher = {Association for Computing Machinery},
	author = {Keegan, Brian and Gergle, Darren and Contractor, Noshir},
	month = oct,
	year = {2011},
	pages = {105--113},
}

@article{gamalielsson_sustainability_2014,
	title = {Sustainability of {Open} {Source} software communities beyond a fork: {How} and why has the {LibreOffice} project evolved?},
	volume = {89},
	issn = {0164-1212},
	shorttitle = {Sustainability of {Open} {Source} software communities beyond a fork},
	url = {https://www.sciencedirect.com/science/article/pii/S0164121213002744},
	doi = {10.1016/j.jss.2013.11.1077},
	urldate = {2026-01-22},
	journal = {Journal of Systems and Software},
	author = {Gamalielsson, Jonas and Lundell, Björn},
	month = mar,
	year = {2014},
	pages = {128--145},
}

@article{tan_how_2019,
	title = {How to {Communicate} when {Submitting} {Patches}: {An} {Empirical} {Study} of the {Linux} {Kernel}},
	volume = {3},
	shorttitle = {How to {Communicate} when {Submitting} {Patches}},
	url = {https://dl.acm.org/doi/10.1145/3359210},
	doi = {10.1145/3359210},
	number = {CSCW},
	urldate = {2026-01-23},
	journal = {Proc. ACM Hum.-Comput. Interact.},
	author = {Tan, Xin and Zhou, Minghui},
	month = nov,
	year = {2019},
	pages = {108:1--108:26},
}

@inproceedings{arya_analysis_2019,
	address = {Montreal, Quebec, Canada},
	series = {{ICSE} '19},
	title = {Analysis and detection of information types of open source software issue discussions},
	url = {https://dl.acm.org/doi/10.1109/ICSE.2019.00058},
	doi = {10.1109/ICSE.2019.00058},
	urldate = {2026-03-09},
	booktitle = {Proceedings of the 41st {International} {Conference} on {Software} {Engineering}},
	publisher = {IEEE Press},
	author = {Arya, Deeksha and Wang, Wenting and Guo, Jin L. C. and Cheng, Jinghui},
	month = may,
	year = {2019},
	pages = {454--464},
}

@inproceedings{champion_underproduction_2021,
	title = {Underproduction: {An} {Approach} for {Measuring} {Risk} in {Open} {Source} {Software}},
	issn = {1534-5351},
	shorttitle = {Underproduction},
	url = {https://ieeexplore.ieee.org/document/9426043},
	doi = {10.1109/SANER50967.2021.00043},
	urldate = {2026-03-09},
	booktitle = {2021 {IEEE} {International} {Conference} on {Software} {Analysis}, {Evolution} and {Reengineering} ({SANER})},
	author = {Champion, Kaylea and Hill, Benjamin Mako},
	month = mar,
	year = {2021},
	note = {ISSN: 1534-5351},
	pages = {388--399},
}

@inproceedings{gerosa_shifting_2021,
	address = {Madrid, Spain},
	series = {{ICSE} '21},
	title = {The {Shifting} {Sands} of {Motivation}: {Revisiting} {What} {Drives} {Contributors} in {Open} {Source}},
	isbn = {978-1-4503-9085-9},
	shorttitle = {The {Shifting} {Sands} of {Motivation}},
	url = {https://dl.acm.org/doi/10.1109/ICSE43902.2021.00098},
	doi = {10.1109/ICSE43902.2021.00098},
	urldate = {2026-03-09},
	booktitle = {Proceedings of the 43rd {International} {Conference} on {Software} {Engineering}},
	publisher = {IEEE Press},
	author = {Gerosa, Marco and Wiese, Igor and Trinkenreich, Bianca and Link, Georg and Robles, Gregorio and Treude, Christoph and Steinmacher, Igor and Sarma, Anita},
	month = nov,
	year = {2021},
	pages = {1046--1058},
}

@article{han_cross-status_2023,
	title = {Cross-status communication and project outcomes in {OSS} development: {A} language style matching perspective},
	volume = {28},
	issn = {1382-3256},
	shorttitle = {Cross-status communication and project outcomes in {OSS} development},
	url = {https://doi.org/10.1007/s10664-023-10298-8},
	doi = {10.1007/s10664-023-10298-8},
	number = {3},
	urldate = {2026-03-09},
	journal = {Empirical Softw. Engg.},
	author = {Han, Yisi and Wang, Zhendong and Feng, Yang and Zhao, Zhihong and Wang, Yi},
	month = may,
	year = {2023},
}

@inproceedings{malloy_quantifying_2017,
	address = {Markham, Ontario, Canada},
	series = {{ESEM} '17},
	title = {Quantifying the transition from python 2 to 3: an empirical study of python applications},
	isbn = {978-1-5090-4039-1},
	shorttitle = {Quantifying the transition from python 2 to 3},
	url = {https://dl.acm.org/doi/10.1109/ESEM.2017.45},
	doi = {10.1109/ESEM.2017.45},
	urldate = {2026-03-09},
	booktitle = {Proceedings of the 11th {ACM}/{IEEE} {International} {Symposium} on {Empirical} {Software} {Engineering} and {Measurement}},
	publisher = {IEEE Press},
	author = {Malloy, Brian A. and Power, James F.},
	month = nov,
	year = {2017},
	pages = {314--323},
}

@inproceedings{orucevic-alagic_network_2014,
	address = {USA},
	series = {{SEAA} '14},
	title = {Network {Analysis} of a {Large} {Scale} {Open} {Source} {Project}},
	isbn = {978-1-4799-5795-8},
	url = {https://doi.org/10.1109/SEAA.2014.50},
	doi = {10.1109/SEAA.2014.50},
	urldate = {2026-03-09},
	booktitle = {Proceedings of the 2014 40th {EUROMICRO} {Conference} on {Software} {Engineering} and {Advanced} {Applications}},
	publisher = {IEEE Computer Society},
	author = {Orucevic-Alagic, Alma and Höst, Martin},
	month = aug,
	year = {2014},
	pages = {25--29},
}

@article{wang_when_2023,
	title = {When conversations turn into work: a taxonomy of converted discussions and issues in {GitHub}},
	volume = {28},
	issn = {1382-3256},
	shorttitle = {When conversations turn into work},
	url = {https://doi.org/10.1007/s10664-023-10366-z},
	doi = {10.1007/s10664-023-10366-z},
	number = {6},
	urldate = {2026-03-09},
	journal = {Empirical Softw. Engg.},
	author = {Wang, Dong and Kondo, Masanari and Kamei, Yasutaka and Kula, Raula Gaikovina and Ubayashi, Naoyasu},
	month = oct,
	year = {2023},
}

@inproceedings{west_contrasting_2005,
	address = {USA},
	series = {{HICSS} '05},
	title = {Contrasting {Community} {Building} in {Sponsored} and {Community} {Founded} {Open} {Source} {Projects}},
	url = {https://doi.org/10.1109/HICSS.2005.166},
	doi = {10.1109/HICSS.2005.166},
	urldate = {2026-03-09},
	booktitle = {Proceedings of the {Proceedings} of the 38th {Annual} {Hawaii} {International} {Conference} on {System} {Sciences} - {Volume} 07},
	publisher = {IEEE Computer Society},
	author = {West, Joel and O'Mahony, Siobhan},
	month = jan,
	year = {2005},
	pages = {196.3},
}

@book{weber_max_1946,
	address = {New York},
	title = {From {Max} {Weber}: {Essays} in {Sociology}},
	isbn = {978-0-19-500462-5},
	url = {https://ia800305.us.archive.org/24/items/frommaxweberessa00webe/frommaxweberessa00webe.pdf},
	publisher = {Oxford University Press},
	author = {Weber, Max and Gerth, H.H and Wright Mills, C.},
	year = {1946},
}

@article{goulart_linguistic_2020,
	title = {Linguistic {Perspectives} on {Register}},
	volume = {6},
	issn = {2333-9683, 2333-9691},
	url = {https://www.annualreviews.org/content/journals/10.1146/annurev-linguistics-011718-012644},
	doi = {10.1146/annurev-linguistics-011718-012644},
	language = {en},
	number = {Volume 6, 2020},
	urldate = {2026-05-01},
	journal = {Annual Review of Linguistics},
	publisher = {Annual Reviews},
	author = {Goulart, Larissa and Gray, Bethany and Staples, Shelley and Black, Amanda and Shelton, Aisha and Biber, Douglas and Egbert, Jesse and Wizner, Stacey},
	month = jan,
	year = {2020},
	pages = {435--455},
}

@article{waldvogel_greetings_2007,
	title = {Greetings and {Closings} in {Workplace} {Email}},
	volume = {12},
	issn = {1083-6101},
	url = {https://doi.org/10.1111/j.1083-6101.2007.00333.x},
	doi = {10.1111/j.1083-6101.2007.00333.x},
	number = {2},
	urldate = {2026-05-01},
	journal = {Journal of Computer-Mediated Communication},
	author = {Waldvogel, Joan},
	month = jan,
	year = {2007},
	pages = {456--477},
}

@article{ervin-tripp_analysis_1964,
	title = {An {Analysis} of the {Interaction} of {Language}, {Topic}, and {Listener}},
	volume = {66},
	issn = {0002-7294},
	url = {https://www.jstor.org/stable/668163},
	number = {6},
	urldate = {2026-05-01},
	journal = {American Anthropologist},
	publisher = {[American Anthropological Association, Wiley]},
	author = {Ervin-Tripp, Susan},
	year = {1964},
	pages = {86--102},
}

@inproceedings{dagenais_creating_2010,
	address = {New York, NY, USA},
	series = {{FSE} '10},
	title = {Creating and evolving developer documentation: understanding the decisions of open source contributors},
	isbn = {978-1-60558-791-2},
	shorttitle = {Creating and evolving developer documentation},
	url = {https://dl.acm.org/doi/10.1145/1882291.1882312},
	doi = {10.1145/1882291.1882312},
	urldate = {2026-04-30},
	booktitle = {Proceedings of the eighteenth {ACM} {SIGSOFT} international symposium on {Foundations} of software engineering},
	publisher = {Association for Computing Machinery},
	author = {Dagenais, Barthélémy and Robillard, Martin P.},
	month = nov,
	year = {2010},
	pages = {127--136},
}

@article{orlikowski_genre_1994,
	title = {Genre {Repertoire}: {The} {Structuring} of {Communicative} {Practices} in {Organizations}},
	volume = {39},
	issn = {0001-8392},
	shorttitle = {Genre {Repertoire}},
	url = {https://www.jstor.org/stable/2393771},
	doi = {10.2307/2393771},
	number = {4},
	urldate = {2026-04-30},
	journal = {Administrative Science Quarterly},
	publisher = {[Sage Publications, Inc., Johnson Graduate School of Management, Cornell University]},
	author = {Orlikowski, Wanda J. and Yates, JoAnne},
	year = {1994},
	pages = {541--574},
}

@book{gumperz_discourse_1982,
	title = {Discourse {Strategies}},
	isbn = {978-0-521-28896-5},
	language = {en},
	publisher = {Cambridge University Press},
	author = {Gumperz, John J.},
	month = sep,
	year = {1982},
	note = {Google-Books-ID: aUJNgHWl\_koC},
}

@article{hinds_communication_1995,
	title = {Communication across {Boundaries}: {Work}, {Structure}, and {Use} of {Communication} {Technologies} in a {Large} {Organization}},
	volume = {6},
	issn = {1526-5455},
	shorttitle = {Communication across {Boundaries}},
	url = {https://doi.org/10.1287/orsc.6.4.373},
	doi = {10.1287/orsc.6.4.373},
	number = {4},
	urldate = {2026-04-30},
	journal = {Organization Science},
	author = {Hinds, Pamela and Kiesler, Sara},
	month = aug,
	year = {1995},
	pages = {373--393},
}

@article{orlikowski_10_2008,
	title = {10 {Sociomateriality}: {Challenging} the {Separation} of {Technology}, {Work} and {Organization}},
	volume = {2},
	issn = {1941-6520, 1941-6067},
	shorttitle = {10 {Sociomateriality}},
	url = {http://journals.aom.org/doi/10.5465/19416520802211644},
	doi = {10.5465/19416520802211644},
	language = {en},
	number = {1},
	urldate = {2026-04-30},
	journal = {Academy of Management Annals},
	author = {Orlikowski, Wanda J. and Scott, Susan V.},
	month = jan,
	year = {2008},
	pages = {433--474},
}

@article{zhang_contributions_2026,
	title = {Contributions, {Collaborations}, and {Transitions}: {Paid} and {Volunteer} {Developers} in the {Rust} {Community}},
	issn = {1049-331X, 1557-7392},
	shorttitle = {Contributions, {Collaborations}, and {Transitions}},
	url = {https://dl.acm.org/doi/10.1145/3789503},
	doi = {10.1145/3789503},
	language = {en},
	urldate = {2026-04-29},
	journal = {ACM Transactions on Software Engineering and Methodology},
	author = {Zhang, Yuxia and Stol, Klaas-Jan and Zhou, Minghui and Zeng, Qunhong and Qin, Mian and Liu, Hui},
	month = feb,
	year = {2026},
	pages = {3789503},
}

@inproceedings{abou_khalil_longitudinal_2019,
	title = {A {Longitudinal} {Analysis} of {Bug} {Handling} {Across} {Eclipse} {Releases}},
	issn = {2576-3148},
	url = {https://ieeexplore.ieee.org/document/8919074},
	doi = {10.1109/ICSME.2019.00010},
	urldate = {2026-08-17},
	booktitle = {2019 {IEEE} {International} {Conference} on {Software} {Maintenance} and {Evolution} ({ICSME})},
	author = {Abou Khalil, Zeinab and Constantinou, Eleni and Mens, Tom and Duchien, Laurence and Quinton, Clément},
	month = sep,
	year = {2019},
	note = {ISSN: 2576-3148},
	pages = {1--12},
}

@incollection{therneau_testing_2000,
	address = {New York, NY},
	title = {Testing {Proportional} {Hazards}},
	isbn = {978-1-4757-3294-8},
	url = {https://doi.org/10.1007/978-1-4757-3294-8_6},
	doi = {10.1007/978-1-4757-3294-8_6},
	language = {en},
	urldate = {2026-08-19},
	booktitle = {Modeling {Survival} {Data}: {Extending} the {Cox} {Model}},
	publisher = {Springer},
	author = {Therneau, Terry M. and Grambsch, Patricia M.},
	editor = {Therneau, Terry M. and Grambsch, Patricia M.},
	year = {2000},
	pages = {127--152},
}

@incollection{therneau_cox_2000,
	address = {New York, NY},
	title = {The {Cox} {Model}},
	isbn = {978-1-4757-3294-8},
	url = {https://doi.org/10.1007/978-1-4757-3294-8_3},
	doi = {10.1007/978-1-4757-3294-8_3},
	language = {en},
	urldate = {2026-08-19},
	booktitle = {Modeling {Survival} {Data}: {Extending} the {Cox} {Model}},
	publisher = {Springer},
	author = {Therneau, Terry M. and Grambsch, Patricia M.},
	editor = {Therneau, Terry M. and Grambsch, Patricia M.},
	year = {2000},
	pages = {39--77},
}

@inproceedings{sedley_minimizing_2013,
	address = {New York, NY, USA},
	series = {{CHI} {EA} '13},
	title = {Minimizing change aversion for the google drive launch},
	isbn = {978-1-4503-1952-2},
	url = {https://dl.acm.org/doi/10.1145/2468356.2468767},
	doi = {10.1145/2468356.2468767},
	urldate = {2026-08-20},
	booktitle = {{CHI} '13 {Extended} {Abstracts} on {Human} {Factors} in {Computing} {Systems}},
	publisher = {Association for Computing Machinery},
	author = {Sedley, Aaron and Müller, Hendrik},
	month = apr,
	year = {2013},
	pages = {2351--2354},
}

@incollection{lievrouw_how_2002,
	address = {1 Oliver's Yard, 55 City Road London EC1Y 1SP},
	title = {How to {Infrastructure}},
	isbn = {978-0-7619-6510-7 978-1-84860-824-5},
	url = {http://sk.sagepub.com/reference/handbook-of-new-media/i1404.xml},
	doi = {10.4135/9781848608245.n12},
	urldate = {2026-08-20},
	booktitle = {Handbook of {New} {Media}: {Social} {Shaping} and {Consequences} of {ICTs}},
	publisher = {SAGE Publications, Ltd},
	author = {Star, Susan Leigh and Bowker, Geoffrey C.},
	collaborator = {Lievrouw, Leah A. and Livingstone, Sonia},
	year = {2002},
	pages = {151--162},
}

@inproceedings{filippova_effects_2016,
	address = {San Francisco California USA},
	title = {The {Effects} and {Antecedents} of {Conflict} in {Free} and {Open} {Source} {Software} {Development}},
	isbn = {978-1-4503-3592-8},
	url = {https://dl.acm.org/doi/10.1145/2818048.2820018},
	doi = {10.1145/2818048.2820018},
	language = {en},
	urldate = {2026-08-27},
	booktitle = {Proceedings of the 19th {ACM} {Conference} on {Computer}-{Supported} {Cooperative} {Work} \& {Social} {Computing}},
	publisher = {ACM},
	author = {Filippova, Anna and Cho, Hichang},
	month = feb,
	year = {2016},
	pages = {705--716},
}

@inproceedings{filippova_mudslinging_2015,
	address = {Vancouver BC Canada},
	title = {Mudslinging and {Manners}: {Unpacking} {Conflict} in {Free} and {Open} {Source} {Software}},
	isbn = {978-1-4503-2922-4},
	shorttitle = {Mudslinging and {Manners}},
	url = {https://dl.acm.org/doi/10.1145/2675133.2675254},
	doi = {10.1145/2675133.2675254},
	language = {en},
	urldate = {2026-08-27},
	booktitle = {Proceedings of the 18th {ACM} {Conference} on {Computer} {Supported} {Cooperative} {Work} \& {Social} {Computing}},
	publisher = {ACM},
	author = {Filippova, Anna and Cho, Hichang},
	month = feb,
	year = {2015},
	pages = {1393--1403},
}

@inproceedings{burke_mind_2008,
	address = {New York, NY, USA},
	series = {{CSCW} '08},
	title = {Mind your {Ps} and {Qs}: the impact of politeness and rudeness in online communities},
	isbn = {978-1-60558-007-4},
	shorttitle = {Mind your {Ps} and {Qs}},
	url = {https://dl.acm.org/doi/10.1145/1460563.1460609},
	doi = {10.1145/1460563.1460609},
	urldate = {2026-08-27},
	booktitle = {Proceedings of the 2008 {ACM} conference on {Computer} supported cooperative work},
	publisher = {Association for Computing Machinery},
	author = {Burke, Moira and Kraut, Robert},
	month = nov,
	year = {2008},
	pages = {281--284},
}

@inproceedings{ko_how_2010,
	address = {New York, NY, USA},
	series = {{CHI} '10},
	title = {How power users help and hinder open bug reporting},
	isbn = {978-1-60558-929-9},
	url = {https://dl.acm.org/doi/10.1145/1753326.1753576},
	doi = {10.1145/1753326.1753576},
	urldate = {2026-10-05},
	booktitle = {Proceedings of the {SIGCHI} {Conference} on {Human} {Factors} in {Computing} {Systems}},
	publisher = {Association for Computing Machinery},
	author = {Ko, Amy J. and Chilana, Parmit K.},
	month = apr,
	year = {2010},
	pages = {1665--1674},
}

@inproceedings{devito_algorithms_2017,
	address = {New York, NY, USA},
	series = {{CHI} '17},
	title = {"{Algorithms} ruin everything": \#{RIPTwitter}, {Folk} {Theories}, and {Resistance} to {Algorithmic} {Change} in {Social} {Media}},
	isbn = {978-1-4503-4655-9},
	shorttitle = {"{Algorithms} ruin everything"},
	url = {https://dl.acm.org/doi/10.1145/3025453.3025659},
	doi = {10.1145/3025453.3025659},
	urldate = {2026-10-05},
	booktitle = {Proceedings of the 2017 {CHI} {Conference} on {Human} {Factors} in {Computing} {Systems}},
	publisher = {Association for Computing Machinery},
	author = {DeVito, Michael Ann and Gergle, Darren and Birnholtz, Jeremy},
	month = may,
	year = {2017},
	pages = {3163--3174},
}

\appendix
\clearpage
\section{Methodology Details}\label{appendix:dsl-methods}

\subsection{Defining Deployment Timelines}
\label{appendix:deployment-timelines}

To ensure that we collect all relevant data, we expand the duration of these feature deployments to range from one month prior to the announcement of the feature's alpha opt-in testing (e.g. HTTPS' opt-in testing was announced on October 3, 2011, we collect data from September 3) to ending 90 days after the feature is deployed in a widespread opt-out form (e.g. \textit{VisualEditor} was deployed on July 1, 2013, we collect data until September 29.) As there is more development activity following the feature deployment date than before --- as evidenced by \textit{VisualEditor}'s deprecation --- the deployment window is longer following opt-out deployment.

\subsection{Data Collection}

\subsubsection{Phabricator Sampling}
\label{appendix:phabricator-sampling}

In our Phabricator data collection, we used natural language key-term searches rather than user-edited labels to account for erroneous human coding. Similar to GitHub Issues or Trello, Phabricator users can tag Tasks with high-level semantic categories or projects. However, at the time of our feature deployments, these labels were not always appropriately applied, especially when Tasks were migrated from Bugzilla (more below). We initially queried for the simple key-terms ``\texttt{visualeditor}'' and ``\texttt{http*}'' during our deployment cases. Given the high amount of irrelevant tasks returned for ``\texttt{http*}'', we only included returned items with titles or descriptions that also contained one of the following tokens: \texttt{http*}, \texttt{login}, \texttt{cert}, \texttt{ssl}, \texttt{tls}.

The WMF's migration of ITS systems limited our ability to identify all discussion participants. Prior to November 2014, the WMF utilized a self-hosted Bugzilla instance as their ITS;\footnote{\href{https://diff.wikimedia.org/2014/11/24/welcome-to-phabricator-wikimedias-new-collaboration-platform/}{Wikimedia Diff Blog: Welcome to Phabricator, Wikimedia's new collaboration platform}} all bug reports from Bugzilla were moved to Phabricator in the November 2014 migration. Although many Bugzilla Tasks were attributed to authors' Phabricator pages and both WMF affiliates and external contributors worked on Bugzilla, we coded Bugzila Tasks without a corresponding Phabricator author as being created by the \texttt{bzimport} utility. Out of the 3126 issues in our final data set, 246 (7.9\%) of them were imported by \texttt{bzimport}; our of the total 21901 Task replies, 923 (4.2\%) of them were imported. While many of these Tasks were created by WMF affiliates, our lack of identifying data meant that we could not code these Tasks as being from WMF affiliates in data analysis.  

\subsubsection{Organizational Affiliation}
\label{appendix:org-affil}

We used two distinct strategies to identify the organizational affiliation of Phabricator accounts. First, we queried all Phabricator accounts that contained the substring ``WMF'' in their usernames on February 28, 2025; this resulted in a list of 324 accounts. Though not a requirement, many WMF employees include this substring in their account name to identify their affiliation. Second, we manually identified WMF employees through blog posts, public development team rosters, and LinkedIn profiles;\footnote{We identified 164 WMF-affiliated technical contributors between 2012-2015, not all had corresponding Phabricator accounts. From this list, we identified employment start and end dates for 113 individuals. If we were not able to identify employment dates, the contributor was coded as WMF-affiliated across all data.} this resulted in a list of 139 Phabricator accounts.  Not all of these WMF affiliates contributed to Task discussions regarding the sampled features. Among the 741 unique Phabricator accounts in our data set, we identified 109 WMF affiliates (14.7\%). 

Collaboration between the WMF and other firms caused issues in contributors' steward status. \textit{VisualEditor} was developed by the WMF in collaboration with Wikia (now Fandom). As such, our current model identifies Wikia contributors as affiliates of the WMF during the \textit{VisualEditor} deployment. This decision does not shape our results as we only identified one Wikia contributor's activity in \textit{VisualEditor} Phabricator discussions and two Wikia contributors' commits to project libraries. The lone Wikia Phabricator participant created five Tasks (0.2\% of the 1,940 in \textit{VisualEditor}) and commented 66 discussion replies (0.5\% of the 11,662 in \textit{VisualEditor}). The Wikia commit authors were responsible for two commits to \texttt{core} (0.04\% of the 4,895 commits during this time period) and 127 commits to \texttt{visualeditor} (4.5\% of 2,784 commits).

For commit data, we used email signatures to identify organizational affiliation of committers to the relevant code repositories. All authors with \texttt{@wikimedia.org} or \texttt{@wikimedia.de} emails were labeled as WMF affiliates. Wikia contributors were identified by the \texttt{@wikia-inc.com} signature. Additionally, we manually identified six WMF employees who were using personal email accounts.

\subsection{Conversational Analysis}

\subsubsection{Label Typology}
\label{appendix:label-typology}

We reduced the dimensionality of Arya et al.'s comprehensive information typology into three kinds of conversational topics, although both gold-standard and LLM labeling applied the original Arya et al. information typology. Arya et al describes ITS discussions as containing 16 unique types of information \cite{arya_analysis_2019}: Expected Behavior, Motivation, Observed Bug Behavior, Bug Reproduction, Investigation and Exploration, Solution Discussion, Contribution and Commitment, Task Progress, Testing, Future Plan, New Issues and Requests, Solution Usage, Workarounds, Issue Content Management, Action on Issue, and Social Conversation. As pre-processed sentences sometimes consisted of only punctuation or truncated words, we added the label ``NA'' to Arya et al.'s information types. These 17 labels are what expert coders and the LLM applied to conversational sentences. However, to clarify subsequent analysis, we grouped similar labels into three sets of interest.  Our label groups are  \textit{existent problems} (EP), which contains the labels `Investigation and Exploration,' `Observed Bug Behavior,' and `Bug Reproduction;' \textit{solutions} (SOL), which contains `Solution Discussion,' `Solution Usage,' `Testing,' `Workarounds,' and `Task Progress,;' and \textit{record keeping} (RK) which contains `Action on Issue,' and `Issue Content Management.'

\subsubsection{Gold-Standard Labels}
\label{appendix:gs-label-method}

To generate gold-standard labels, four expert coders manually applied the information labels to a sample of Task comments. First, three initial coders were provided with a throwaway set of 285 sentences and a prompt to apply the Arya et al. labels \cite{arya_analysis_2019} that best applied to the sentence. The three coders  met and discussed annotations and edge cases, resolving any disagreements and generating shared understanding of label constructs. Then, the coders independently applied content labels to 130 Task discussions (4.17\% of the Tasks in our data set) containing a total of 833 comments and 2616 sentences. Task sampling was stratified in an attempt to adequately represent different feature cases, author affiliations, and phases of the feature deployment (shown in Equation \ref{eq:sampling-prob} in Appendix \ref{appendix:sampling-prob}). After a fourth expert coder reviewed the three initial coded datasets, one coder's labels were discarded due to overly-repetitive codes. We generated our gold-standard set of annotations by combining the two remaining coders' labels, with the fourth expert coder acting as a tie-breaker in case of disagreement. 

\subsubsection{LLM-Generated Labels}
\label{appendix:llm-labels}

We applied Arya et al.'s codes \cite{arya_analysis_2019} to all sentences in our data set via an unsupervised single-shot classification task with a local \texttt{allenai/Olmo-3.1-32B-Instruct} model. The model did not sample in text generation. This is equivalent to setting \texttt{temperature} to 0; ensuring deterministic generation samples. Although OLMO 3.1 models are not the best-performing LLMs for text classification tasks, we selected an open source and open weight LLM to support study reproducibility. Comments were pre-processed following Arya et al's original method and sentences were segmented using the Stanford NLP sentence tagger \cite{arya_analysis_2019, manning_stanford_2014}. 

\subsubsection{Stylistic Measures}
\label{appendix:style-measures}

To measure dimensions of conversational style, we leveraged pre-existing stylistic feature vectors with principal component analysis (PCA). We used \texttt{BiberPlus}, a Python toolikit that counts the prevalence of 96 text features derived from Biber's metrics of linguistic style \cite{biber_complexity_1992, alkiek_neurobiber_2025}.Each comment in our data was pre-processed following the same procedure defined in Section \ref{subsub:machine-tagging}. To account for varying length of comment text, we normalized the \texttt{BiberPlus} feature values over 100 tokens.  Similar to GitHub Issues' linked pull-requests function, Phabricator Tasks often contained bot-generated comments linking to Task-relevant code changes. As we were focused on how human contributors talked to each other, we removed these bot comments when calculating stylistic PCA measures.\footnote{We removed 1770 (15.2\% of all \textit{VisualEditor} comments), 361 (9.9\% of \textit{HTTPS-login}), and 1594 (24.1\% of \textit{HTTP-deprecation}) bot-generated comments from the three cases, respectively.} We used the \texttt{sklearn} PCA function to fit enough principal components to account for 90\% of the variance within our data's \texttt{BiberPlus} feature vectors\cite{pedregosa_scikit-learn_2011}; this approach generated 25 principal components.

Given the inequality of component variability across the set of 25 principal components (PCs), we only manually interpreted the four PCs that contained the most variance. These four accounted for 61.2\% of the variance within the set. Conversely, the four PCs containing the least variance only accounted for 2.8\%. For each of the top four PCs, we manually reviewed the ten most weighted \texttt{BiberPlus} features and the texts of representative comments. The four interpreted PCs were: lengthy discussion to brief updates (PC1); a proxy measurement of sentence length (PC2); expressive, first person comments to dry, third person statements (PC3); and technical jargon to non-technical observations (PC4). 

\clearpage
\subsection{Bias-Corrected Modeling}

\subsubsection{Notation Table for Downstream Modeling Variables}
\label{appendix:dsl-notation-table}

\begin{center}
  \captionof{table}{Notation table for all relevant measures and variables used in the DSL linear regression model.}
  \label{tab:dsl-variables}
  \begin{tabular}{lll} 
    \toprule
    Notation & Variable & Type  \\
    \midrule
    $i$ & Task Index & Numeric \\
    $Y$ & Task resolution by feature deployment + 90 days & Boolean \\
    $requests$ & ${\text{Set of Task author comments before resolution}}$ & Set \\
    $W$ & Relative weeks to feature deployment & Numeric \\
    $C$ & Feature Deployment Case & Categorical \\
    $EP$ & \% of sentences tagged `Existent Problems'& Numeric \\
    $SOL$ & \% of sentences tagged `Solutions'& Numeric \\
    $RK$ & \% of sentences tagged  `Record Keeping'& Numeric\\
    $PC3$ & Median PC3 value & Numeric \\
    $PC4$ & Median PC4 value & Numeric \\
    $nComments$ & Number of Comments within Task, prior to resolution & Numeric\\
    $AuthorAffil$ & WMF Affiliation; see Section \ref{subsubsection: phabricator-data} & Boolean \\
    \bottomrule
  \end{tabular}
\end{center}

\subsubsection{Probability of Task Sampling for Gold-standard Labeling}
\label{appendix:sampling-prob}
\begin{equation} \label{eq:sampling-prob}
P(isCoded \mid C_i, P_i, AuthorAffil_i) = \begin{cases}
 0.045 & \text{if } C_i = \text{VisualEditor} \text{ AND } \\ &  (P_i = 3 \text{ AND } AuthorAffil_i = TRUE \text{ AND }  \\ &
 \text{not selected in first round of sampling})\\
0.021 & \text{if } C_i = \text{VisualEditor} \text{ AND } \\ & !(P_i = 3 \text{ AND } AuthorAffil_i = TRUE\text{ AND } \\ &
 \text{not selected in first round of sampling})\\
0.086  & \text{if } C_i = \text{HTTPS-login}  \\
0.055 & \text{if } C_i = \text{HTTP-deprecation}
\end{cases}
\end{equation}

\subsubsection{DSL Modeling Formalization}
\label{appendix:dsl-formalization}
To explain how we use bias-correction approaches in downstream modeling, this section will present formulae for DSL bias-correction of the issue content labels. 

All of our bias-corrected terms represent the proportion of sentences in a set of comments that are labeled with a specific category of issue content. Specifically, we look at the proportion of comments written by the Task author prior to closure ($requests$) which contained the aggregated ITS information categories defined in Section \ref{subsub:machine-tagging}: existent problems ($EP$), solutions ($SOL$), and record keeping ($RK$). 

To illustrate the construction of our model's three pseudo-outcome variables ($\tilde{EP}_{requests}$, $\tilde{SOL}_{requests}$, $\tilde{RK}_{requests}$) we present the formalization of $\tilde{EP}_{requests}$ in DSL \cite{egami_using_2023}. The uncorrected proportion of LLM-generated labels ($\hat{ep}$) relies on the machine annotation function ($o$), the set of sentences ($S$) in a given Task ($i$), and the set of all possible valid labels in the information typology ($L$). In our $\tilde{EP}_{requests}$ examples, the relevant subset of labels ($EP$) is represented as $\ell$. For $\tilde{EP}_{requests}$ the relevant set of information type labels contains `Investigation and Exploration,' `Observed Bug Behavior,' and `Bug Reproduction.' The uncorrected machine annotation proportion $\hat{ep}$ is specified in Equation \ref{eq:olmo-label-prop}. 

\begin{equation} \label{eq:olmo-label-prop}
\hat{ep}(S_i) = \frac{\displaystyle\sum_{s \in S_i} |o(s)\in \ell|}{\displaystyle\sum_{s \in S_i} |o(s) \in L|} 
\end{equation}

Next, we correct $\hat{ep}$ using the gold-standard labels $ep$ for a specific set of comments. In DSL, this is done by adjusting the LLM-generated proportion with a weighted correction term generated from the difference between $\hat{ep}$ and $ep$ \cite{egami_using_2023}. The formula for the term is shown in Equation \ref{eq:bc-term}; the gold-standard sampling probabilities ($P(isCoded \mid C_i, P_i, AuthorAffil_i)$) are specified in Appendix \ref{appendix:sampling-prob}, Equation \ref{eq:sampling-prob}.

\begin{equation} \label{eq:bc-term}
\tilde{EP}_{S_i} = \hat{ep}(S_i) + \frac{isCoded_i}{P(isCoded \mid C_i, P_i, AuthorAffil_i)}(ep(S_i) - \hat{ep}(S_i))
\end{equation}

\noindent The only difference between the formal specification of $\tilde{EP}_{S_i}$ and the other two bias-corrected labels is
which subset of information types ($EP$, $SOL$, $RK$) are included.

\section{Supplementary Results and Findings}
\FloatBarrier

\subsection{Tables of Task Outcomes and Priorities}
\label{appendix:outcome-tables}

\begin{table}[!htbp]
  \centering
  \small
  \setlength{\tabcolsep}{4pt}
  \caption{Phabricator Task outcomes by feature deployment and Task author affiliation. Cells report the percentage of each population's Tasks with that status at data collection (February 28, 2025), with Task counts in parentheses. Dashes indicate no Tasks.}
  \label{tab:task-outcomes}
  \begin{tabular}{@{}lrrrrrrr@{}}
    \toprule
     & & \multicolumn{1}{c}{Fixed} & \multicolumn{3}{c}{Rejected} & \multicolumn{2}{c}{Unresolved} \\
    \cmidrule(lr){3-3} \cmidrule(lr){4-6} \cmidrule(l){7-8}
    Task author & $N$ & Resolved & Declined & Invalid & Duplicate & Open & Stalled / in progress \\
    \midrule
    \multicolumn{8}{@{}l}{\textit{VisualEditor}} \\
    \quad External        &   929 & 75.0 (697)  &  9.9 (92)  &  3.9 (36) & 1.6 (15) & 9.5 (88)  & 0.1 (1) \\
    \quad WMF             &   897 & 80.0 (718)  &  6.5 (58)  &  4.5 (40) & 0.4 (4)  & 8.6 (77)  & --      \\
    \quad Bugzilla import &   114 & 68.4 (78)   & 11.4 (13)  & 11.4 (13) & 0.9 (1)  & 7.0 (8)   & 0.9 (1) \\
    \addlinespace
    \multicolumn{8}{@{}l}{\textit{HTTPS-login}} \\
    \quad External        &   247 & 70.4 (174)  & 19.0 (47)  &  4.9 (12) & 1.2 (3)  & 4.5 (11)  & --      \\
    \quad WMF             &   123 & 78.0 (96)   & 10.6 (13)  &  8.9 (11) & 0.8 (1)  & 1.6 (2)   & --      \\
    \quad Bugzilla import &    94 & 54.3 (51)   & 18.1 (17)  & 21.3 (20) & 1.1 (1)  & 5.3 (5)   & --      \\
    \addlinespace
    \multicolumn{8}{@{}l}{\textit{HTTP-deprecation}} \\
    \quad External        &   385 & 66.8 (257)  & 13.5 (52)  &  6.0 (23) & 8.1 (31) & 5.5 (21)  & 0.3 (1) \\
    \quad WMF             &   299 & 73.6 (220)  & 14.4 (43)  &  4.7 (14) & 4.0 (12) & 3.3 (10)  & --      \\
    \quad Bugzilla import &    38 & 71.1 (27)   & 13.2 (5)   & 15.8 (6)  & --       & --        & --      \\
    \midrule
    \multicolumn{8}{@{}l}{\textit{All cases}} \\
    \quad External        & 1,561 & 72.3 (1128) & 12.2 (191) &  4.5 (71) & 3.1 (49) & 7.7 (120) & 0.1 (2) \\
    \quad WMF             & 1,319 & 78.4 (1034) &  8.6 (114) &  4.9 (65) & 1.3 (17) & 6.7 (89)  & --      \\
    \quad Bugzilla import &   246 & 63.4 (156)  & 14.2 (35)  & 15.9 (39) & 0.8 (2)  & 5.3 (13)  & 0.4 (1) \\
    \bottomrule
  \end{tabular}
\end{table}

\begin{table}[t]
  \centering
  \small
  \setlength{\tabcolsep}{4pt}
  \caption{Phabricator Task priority labels by feature deployment and Task author affiliation. Cells report the percentage of each population's Tasks with that priority at data collection (February 28, 2025), with counts in parentheses.}
  \label{tab:task-priorities}
  \begin{tabular}{@{}lrrrrrrr@{}}
    \toprule
     & & \multicolumn{5}{c}{Triaged} & \multicolumn{1}{c}{Untriaged} \\
    \cmidrule(lr){3-7} \cmidrule(l){8-8}
    Task author & $N$ & Unbreak Now! & High & Medium & Low & Lowest & Needs Triage \\
    \midrule
    \multicolumn{8}{@{}l}{\textit{VisualEditor}} \\
    \quad External        &   929 & 4.2 (39) & 22.9 (213) & 29.1 (270) & 14.5 (135) & 3.1 (29) & 26.2 (243) \\
    \quad WMF             &   897 & 6.4 (57) & 31.2 (280) & 27.3 (245) & 15.8 (142) & 1.8 (16) & 17.5 (157) \\
    \quad Bugzilla import &   114 & 3.5 (4)  & 21.1 (24)  & 29.8 (34)  & 10.5 (12)  & 3.5 (4)  & 31.6 (36)  \\
    \addlinespace
    \multicolumn{8}{@{}l}{\textit{HTTPS-login}} \\
    \quad External        &   247 & 2.0 (5)  & 14.6 (36)  & 35.2 (87)  & 17.4 (43)  & 4.9 (12) & 25.9 (64)  \\
    \quad WMF             &   123 & 4.1 (5)  & 17.1 (21)  & 30.1 (37)  & 10.6 (13)  & 2.4 (3)  & 35.8 (44)  \\
    \quad Bugzilla import &    94 & 2.1 (2)  &  8.5 (8)   & 27.7 (26)  & 20.2 (19)  & 6.4 (6)  & 35.1 (33)  \\
    \addlinespace
    \multicolumn{8}{@{}l}{\textit{HTTP-deprecation}} \\
    \quad External        &   385 & 4.9 (19) & 15.1 (58)  & 26.8 (103) &  9.9 (38)  & 7.3 (28) & 36.1 (139) \\
    \quad WMF             &   299 & 5.4 (16) & 12.7 (38)  & 37.8 (113) & 11.7 (35)  & 1.7 (5)  & 30.8 (92)  \\
    \quad Bugzilla import &    38 & 2.6 (1)  & 13.2 (5)   & 23.7 (9)   & 13.2 (5)   & 5.3 (2)  & 42.1 (16)  \\
    \midrule
    \multicolumn{8}{@{}l}{\textit{All cases}} \\
    \quad External        & 1,561 & 4.0 (63) & 19.7 (307) & 29.5 (460) & 13.8 (216) & 4.4 (69) & 28.6 (446) \\
    \quad WMF             & 1,319 & 5.9 (78) & 25.7 (339) & 29.9 (395) & 14.4 (190) & 1.8 (24) & 22.2 (293) \\
    \quad Bugzilla import &   246 & 2.8 (7)  & 15.0 (37)  & 28.0 (69)  & 14.6 (36)  & 4.9 (12) & 34.6 (85)  \\
    \bottomrule
  \end{tabular}
\end{table}

\subsection{Survival Model Results}
\label{appendix:survival-results}
\begin{table}[h]
  \centering
  \small
  \caption{Cox proportional-hazards model of Task closure by priority label. Baseline hazards are stratified by feature case. Hazard ratios (HR) above 1 indicate faster closure. Priority effects are relative to Medium priority; week is the Task's creation week relative to feature deployment. $N = 2{,}880$ Tasks, $2{,}668$ closures; likelihood-ratio test $\chi^2 = 973.2$ on 6 df, $p < 0.001$.}
  \label{tab:cox-priority}
  \begin{tabular}{@{}lrrrcr@{}}
    \toprule
    Term & $\beta$ & SE & HR & 95\% CI & $p$ \\
    \midrule
    Week index                 & $-0.006$ & 0.001 & 0.994 & [0.993, 0.996] & $<0.001$ \\
    \addlinespace
    \multicolumn{6}{@{}l}{\textit{Priority (ref.\ Medium)}} \\
    \quad Unbreak Now!         & 1.651    & 0.095 & 5.213 & [4.330, 6.276] & $<0.001$ \\
    \quad High                 & 0.941    & 0.056 & 2.562 & [2.295, 2.861] & $<0.001$ \\
    \quad Low                  & $-0.366$ & 0.067 & 0.694 & [0.609, 0.791] & $<0.001$ \\
    \quad Lowest               & $-0.464$ & 0.123 & 0.629 & [0.495, 0.800] & $<0.001$ \\
    \quad Needs Triage         & 1.217    & 0.055 & 3.376 & [3.029, 3.763] & $<0.001$ \\
    \bottomrule
  \end{tabular}
\end{table}

\begin{table}[h]
  \centering
  \small
  \caption{Cox proportional-hazards model of time to Task closure by author affiliation. Baseline hazards are stratified by feature case and priority label. The WMF effect is the hazard ratio (HR) of WMF-affiliated vs.\ external Tasks at Medium priority; interaction terms give the multiplicative change in that HR at each other priority level. HR above 1 indicates faster closure. Bugzilla-imported Tasks are excluded. $N = 2{,}880$ Tasks, $2{,}668$ closures; likelihood-ratio test $\chi^2 = 33.1$ on 7 df, $p < 0.001$; concordance $= 0.553$.}
  \label{tab:cox-closure}
  \begin{tabular}{@{}lrrrcr@{}}
    \toprule
    Term & $\beta$ & SE & HR & 95\% CI & $p$ \\
    \midrule
    Week index                 & $-0.005$ & 0.001 & 0.996 & [0.994, 0.997] & $<0.001$ \\
    WMF author ($\beta_2$)     & 0.085    & 0.074 & 1.089 & [0.942, 1.259] & 0.250 \\
    \addlinespace
    \multicolumn{6}{@{}l}{\textit{WMF author $\times$ priority ($\gamma_p$, ref.\ Medium)}} \\
    \quad Unbreak Now!         & $-0.008$ & 0.191 & 0.992 & [0.682, 1.443] & 0.965 \\
    \quad High                 & 0.038    & 0.110 & 1.039 & [0.838, 1.288] & 0.727 \\
    \quad Low                  & 0.158    & 0.135 & 1.171 & [0.899, 1.526] & 0.241 \\
    \quad Lowest               & $-0.470$ & 0.297 & 0.625 & [0.349, 1.118] & 0.113 \\
    \quad Needs Triage         & $-0.033$ & 0.106 & 0.968 & [0.786, 1.191] & 0.756 \\
    \bottomrule
  \end{tabular}
\end{table}

\begin{table}[h]
  \centering
  \small
  \caption{Cox proportional-hazards model of Task resolution by author affiliation. Baseline hazards are stratified by feature case and priority label. The WMF effect is the hazard ratio (HR) of WMF-affiliated vs.\ external Tasks at Medium priority; interaction terms give the multiplicative change in that HR at each other priority level. HR above 1 indicates faster resolution. Bugzilla-imported Tasks are excluded. $N = 2{,}880$ Tasks, $2{,}162$ resolutions; likelihood-ratio test $\chi^2 = 35.3$ on 7 df, $p < 0.001$; concordance $= 0.555$.}
  \label{tab:cox-resolution}
  \begin{tabular}{@{}lrrrcr@{}}
    \toprule
    Term & $\beta$ & SE & HR & 95\% CI & $p$ \\
    \midrule
    Week index                 & $-0.005$ & 0.001 & 0.995 & [0.993, 0.997] & $<0.001$ \\
    WMF author ($\beta_2$)     & 0.071    & 0.082 & 1.074 & [0.915, 1.261] & 0.382 \\
    \addlinespace
    \multicolumn{6}{@{}l}{\textit{WMF author $\times$ priority ($\gamma_p$, ref.\ Medium)}} \\
    \quad Unbreak Now!         & $-0.034$ & 0.196 & 0.966 & [0.658, 1.418] & 0.860 \\
    \quad High                 & 0.082    & 0.117 & 1.086 & [0.863, 1.366] & 0.482 \\
    \quad Low                  & 0.294    & 0.157 & 1.342 & [0.988, 1.824] & 0.060 \\
    \quad Lowest               & $-0.600$ & 0.433 & 0.549 & [0.235, 1.283] & 0.166 \\
    \quad Needs Triage         & 0.040    & 0.120 & 1.041 & [0.823, 1.316] & 0.739 \\
    \bottomrule
  \end{tabular}
\end{table}

\begin{table}[H]
  \caption{Kaplan--Meier estimates for six groups formed by feature deployment (\textit{VisualEditor}, \textit{HTTPS-login}, \textit{HTTP-deprecation}) crossed with the Task author's WMF affiliation (External, WMF), reporting number at risk, events, median survival, and 95 percent confidence limits (Lower Confidence Limit, Upper Confidence Limit).}
  \label{tab:km-median-by-source-wmf}
  \centering
  \begin{tabular}{llrrrrr}
    \toprule
    Case & TaskAuthor & $n$ & Events & Median & 0.95LCL & 0.95UCL \\
    \midrule
    \textit{VisualEditor} & External & 929 & 840 & 108.7 & 74.2 & 125.9 \\
    \textit{VisualEditor} & WMF  & 897 & 820 & 39.3  & 31.7 & 56.7 \\
    \textit{HTTPS-login}& External & 247 & 236 & 103.8 & 68.7 & 182.4 \\
    \textit{HTTPS-login} & WMF  & 123 & 121 & 38.5  & 15.9 & 104.0 \\
    \textit{HTTP-deprecation} & External & 385 & 362 & 50.9  & 29.0 & 78.6 \\
    \textit{HTTP-deprecation} & WMF  & 299 & 289 & 45.9  & 28.3 & 90.8 \\
    \bottomrule
  \end{tabular}
  \Description{Kaplan--Meier estimates for six groups formed by feature deployment (\textit{VisualEditor}, \textit{HTTPS-login}, \textit{HTTP-deprecation}) crossed with the Task author's WMF affiliation (External, WMF), reporting number at risk, events, median survival, and 95 percent confidence limits (Lower Confidence Limit, Upper Confidence Limit).}
\end{table}

\FloatBarrier
\subsection{Tables of DSL Regressions for Comments' Semantic Focus}
\label{appendix:comment-dsl-table}

\begin{table*}[!htbp]
  \caption{Design-based supervised learning (DSL) estimates for comment-level existing problems (EP) proportions. Sampling probabilities for gold-standard labeling are defined in Appendix \ref{appendix:sampling-prob}. Standard errors are clustered by source. 95\% confidence intervals are reported; DSL models do not report $R^2$ values..}
  \label{tab:dsl-ep-coefficients}
  \centering
  \begin{tabular}{lrrrrrl}
    \toprule
    Term & Estimate & Std. Error & CI Lower & CI Upper & $p$ & \\
    \midrule
    \texttt{(Intercept)}                          & \rnd{0.4636}  & \rnd{0.0496} & \rnd{0.3665}  & \rnd{0.5608}  & \rnd{0.0000} & * \\
    \texttt{as.factor(source)c2}                  & \rnd{-0.1096} & \rnd{0.0121} & \rnd{-0.1333} & \rnd{-0.0860} & \rnd{0.0000} & * \\
    \texttt{as.factor(source)c3}                  & \rnd{-0.0487} & \rnd{0.0126} & \rnd{-0.0734} & \rnd{-0.0240} & \rnd{0.0001} & * \\
    \texttt{isAuthorWMFBzImport}                  & \rnd{-0.0078} & \rnd{0.1399} & \rnd{-0.2819} & \rnd{0.2664}  & \rnd{0.9556} &     \\
    \texttt{isAuthorWMFTRUE}                      & \rnd{0.0165}  & \rnd{0.0227} & \rnd{-0.0279} & \rnd{0.0609}  & \rnd{0.4653} &     \\
    \texttt{same\_authorTRUE}                     & \rnd{0.2197}  & \rnd{0.0143} & \rnd{0.1916}  & \rnd{0.2478}  & \rnd{0.0000} & * \\
    \texttt{week\_index}                          & \rnd{-0.0001} & \rnd{0.0004} & \rnd{-0.0008} & \rnd{0.0006}  & \rnd{0.7169} &     \\
    \texttt{isAfter}                              & \rnd{-0.0390} & \rnd{0.0260} & \rnd{-0.0899} & \rnd{0.0120}  & \rnd{0.1338} &     \\
    \texttt{comment\_index}                       & \rnd{-0.0001} & \rnd{0.0000} & \rnd{-0.0002} & \rnd{-0.0001} & \rnd{0.0000} & * \\
    \texttt{priorityLowest}                       & \rnd{-0.1804} & \rnd{0.0162} & \rnd{-0.2122} & \rnd{-0.1486} & \rnd{0.0000} & * \\
    \texttt{priorityLow}                          & \rnd{-0.0557} & \rnd{0.0320} & \rnd{-0.1184} & \rnd{0.0070}  & \rnd{0.0816} &     \\
    \texttt{priorityMedium}                       & \rnd{-0.1567} & \rnd{0.0627} & \rnd{-0.2796} & \rnd{-0.0338} & \rnd{0.0125} & * \\
    \texttt{priorityHigh}                         & \rnd{-0.0151} & \rnd{0.0214} & \rnd{-0.0571} & \rnd{0.0269}  & \rnd{0.4803} &     \\
    \texttt{priorityUnbreak Now!}                 & \rnd{0.0489}  & \rnd{0.0349} & \rnd{-0.0195} & \rnd{0.1172}  & \rnd{0.1615} &     \\
    \texttt{isAuthorWMFBzImport:same\_authorTRUE} & \rnd{-0.0023} & \rnd{0.1055} & \rnd{-0.2091} & \rnd{0.2046}  & \rnd{0.9829} &     \\
    \texttt{isAuthorWMFTRUE:same\_authorTRUE}     & \rnd{-0.1810} & \rnd{0.0175} & \rnd{-0.2152} & \rnd{-0.1467} & \rnd{0.0000} & * \\
    \texttt{week\_index:isAfter}                  & \rnd{-0.0001} & \rnd{0.0005} & \rnd{-0.0010} & \rnd{0.0008}  & \rnd{0.7989} &     \\
    \midrule
    Num obs. & 18176 \\
    Num labeled obs. & 833 \\
    \bottomrule
    \multicolumn{7}{l}{\footnotesize * Null hypothesis value outside of the confidence interval} \\
  \end{tabular}
  \Description{Seventeen model terms with design-based supervised learning estimates, clustered standard errors, lower and upper 95 percent confidence limits, p-values, and a flag marking terms whose confidence interval excludes zero.}
\end{table*}

\begin{table*}[!htbp]
  \caption{Design-based supervised learning (DSL) estimates for comment-level solution (SOL) proportions. Sampling probabilities for gold-standard labeling are defined in Appendix \ref{appendix:sampling-prob}. Standard errors are clustered by source. 95\% confidence intervals are reported; DSL models do not report $R^2$ values..}
  \label{tab:dsl-sol-coefficients}
  \centering
  \begin{tabular}{lrrrrrl}
    \toprule
    Term & Estimate & Std. Error & CI Lower & CI Upper & $p$ & \\
    \midrule
    \texttt{(Intercept)}                          & \rnd{0.2102}  & \rnd{0.0577} & \rnd{0.0971}  & \rnd{0.3234}  & \rnd{0.0003} & * \\
    \texttt{as.factor(source)c2}                  & \rnd{0.0354}  & \rnd{0.0222} & \rnd{-0.0082} & \rnd{0.0790}  & \rnd{0.1116} &     \\
    \texttt{as.factor(source)c3}                  & \rnd{0.0713}  & \rnd{0.0188} & \rnd{0.0345}  & \rnd{0.1081}  & \rnd{0.0001} & * \\
    \texttt{isAuthorWMFBzImport}                  & \rnd{-0.0321} & \rnd{0.1906} & \rnd{-0.4058} & \rnd{0.3415}  & \rnd{0.8662} &     \\
    \texttt{isAuthorWMFTRUE}                      & \rnd{-0.0243} & \rnd{0.0207} & \rnd{-0.0648} & \rnd{0.0163}  & \rnd{0.2410} &     \\
    \texttt{same\_authorTRUE}                     & \rnd{-0.1667} & \rnd{0.0190} & \rnd{-0.2039} & \rnd{-0.1295} & \rnd{0.0000} & * \\
    \texttt{week\_index}                          & \rnd{-0.0001} & \rnd{0.0011} & \rnd{-0.0022} & \rnd{0.0020}  & \rnd{0.9222} &     \\
    \texttt{isAfter}                              & \rnd{0.1022}  & \rnd{0.0154} & \rnd{0.0720}  & \rnd{0.1325}  & \rnd{0.0000} & * \\
    \texttt{comment\_index}                       & \rnd{0.0001}  & \rnd{0.0000} & \rnd{0.0000}  & \rnd{0.0001}  & \rnd{0.0000} & * \\
    \texttt{priorityLowest}                       & \rnd{0.0763}  & \rnd{0.0703} & \rnd{-0.0615} & \rnd{0.2141}  & \rnd{0.2776} &     \\
    \texttt{priorityLow}                          & \rnd{0.0567}  & \rnd{0.0732} & \rnd{-0.0868} & \rnd{0.2002}  & \rnd{0.4385} &     \\
    \texttt{priorityMedium}                       & \rnd{0.1679}  & \rnd{0.1029} & \rnd{-0.0339} & \rnd{0.3696}  & \rnd{0.1029} &     \\
    \texttt{priorityHigh}                         & \rnd{-0.0442} & \rnd{0.0386} & \rnd{-0.1199} & \rnd{0.0314}  & \rnd{0.2520} &     \\
    \texttt{priorityUnbreak Now!}                 & \rnd{0.0024}  & \rnd{0.0292} & \rnd{-0.0547} & \rnd{0.0596}  & \rnd{0.9334} &     \\
    \texttt{isAuthorWMFBzImport:same\_authorTRUE} & \rnd{0.0140}  & \rnd{0.1697} & \rnd{-0.3187} & \rnd{0.3466}  & \rnd{0.9343} &     \\
    \texttt{isAuthorWMFTRUE:same\_authorTRUE}     & \rnd{0.1428}  & \rnd{0.0518} & \rnd{0.0412}  & \rnd{0.2444}  & \rnd{0.0059} & *  \\
    \texttt{week\_index:isAfter}                  & \rnd{-0.0002} & \rnd{0.0011} & \rnd{-0.0023} & \rnd{0.0020}  & \rnd{0.8690} &     \\
    \midrule
    Num obs. & 18176 \\
    Num labeled obs. & 833\\
    \bottomrule
    \multicolumn{7}{l}{\footnotesize * Null hypothesis value outside of the confidence interval} \\
  \end{tabular}
  \Description{Seventeen model terms with design-based supervised learning estimates, clustered standard errors, lower and upper 95 percent confidence limits, p-values, and significance stars, each formatted through a rounding macro.}
\end{table*}

\begin{table*}[!htbp]
  \caption{Design-based supervised learning (DSL) estimates for comment-level record keeping (RK) proportions. Sampling probabilities for gold-standard labeling are defined in Appendix \ref{appendix:sampling-prob}. Standard errors are clustered by source. 95\% confidence intervals are reported; DSL models do not report $R^2$ values..}
  \label{tab:dsl-rk-coefficients}
  \centering
  \begin{tabular}{lrrrrrl}
    \toprule
    Term & Estimate & Std. Error & CI Lower & CI Upper & $p$ & \\
    \midrule
    \texttt{(Intercept)}                          & \rnd{0.1265}  & \rnd{0.0317} & \rnd{0.0644}  & \rnd{0.1886}  & \rnd{0.0001} & * \\
    \texttt{as.factor(source)c2}                  & \rnd{0.1226}  & \rnd{0.0054} & \rnd{0.1120}  & \rnd{0.1332}  & \rnd{0.0000} & * \\
    \texttt{as.factor(source)c3}                  & \rnd{0.0288}  & \rnd{0.0061} & \rnd{0.0169}  & \rnd{0.0407}  & \rnd{0.0000} & * \\
    \texttt{isAuthorWMFBzImport}                  & \rnd{-0.0529} & \rnd{0.0913} & \rnd{-0.2319} & \rnd{0.1260}  & \rnd{0.5619} &     \\
    \texttt{isAuthorWMFTRUE}                      & \rnd{0.0490}  & \rnd{0.0195} & \rnd{0.0108}  & \rnd{0.0872}  & \rnd{0.0119} & * \\
    \texttt{same\_authorTRUE}                     & \rnd{-0.0357} & \rnd{0.0237} & \rnd{-0.0822} & \rnd{0.0108}  & \rnd{0.1324} &     \\
    \texttt{week\_index}                          & \rnd{0.0000}  & \rnd{0.0004} & \rnd{-0.0007} & \rnd{0.0007}  & \rnd{0.9551} &     \\
    \texttt{isAfter}                              & \rnd{0.0147}  & \rnd{0.0277} & \rnd{-0.0395} & \rnd{0.0690}  & \rnd{0.5943} &     \\
    \texttt{comment\_index}                       & \rnd{0.0001}  & \rnd{0.0000} & \rnd{0.0001}  & \rnd{0.0001}  & \rnd{0.0000} & * \\
    \texttt{priorityLowest}                       & \rnd{-0.0388} & \rnd{0.0339} & \rnd{-0.1052} & \rnd{0.0276}  & \rnd{0.2524} &     \\
    \texttt{priorityLow}                          & \rnd{-0.0589} & \rnd{0.0328} & \rnd{-0.1232} & \rnd{0.0054}  & \rnd{0.0728} &     \\
    \texttt{priorityMedium}                       & \rnd{-0.1018} & \rnd{0.0549} & \rnd{-0.2094} & \rnd{0.0058}  & \rnd{0.0637} &     \\
    \texttt{priorityHigh}                         & \rnd{-0.0097} & \rnd{0.0262} & \rnd{-0.0611} & \rnd{0.0416}  & \rnd{0.7102} &     \\
    \texttt{priorityUnbreak Now!}                 & \rnd{-0.2289} & \rnd{0.1019} & \rnd{-0.4286} & \rnd{-0.0291} & \rnd{0.0247} & * \\
    \texttt{isAuthorWMFBzImport:same\_authorTRUE} & \rnd{-0.1116} & \rnd{0.1502} & \rnd{-0.4060} & \rnd{0.1828}  & \rnd{0.4577} &     \\
    \texttt{isAuthorWMFTRUE:same\_authorTRUE}     & \rnd{-0.0331} & \rnd{0.0358} & \rnd{-0.1032} & \rnd{0.0370}  & \rnd{0.3551} &     \\
    \texttt{week\_index:isAfter}                  & \rnd{0.0001}  & \rnd{0.0003} & \rnd{-0.0006} & \rnd{0.0007}  & \rnd{0.8396} &     \\
    \midrule
    Num obs. & 18176 \\
    Num labeled obs. & 833 \\
    \bottomrule
    \multicolumn{7}{l}{\footnotesize * Null hypothesis value outside of the confidence interval} \\
  \end{tabular}
  \Description{Seventeen model terms with design-based supervised learning estimates, clustered standard errors, lower and upper 95 percent confidence limits, p-values, and a flag marking terms whose confidence interval excludes zero.}
\end{table*}



\end{document}